\documentclass[10pt,a4paper]{article}
\usepackage{caster-paper}
\usepackage{algorithm}
\usepackage{algorithmic}
\usepackage{placeins}
\usepackage{wrapfig}
\usepackage{multirow}
\usepackage{colortbl}
\usepackage{marvosym}
\newcommand{\papertitle}{Rider: Effective Acceleration of Rollback-Capable Diffusion Language Models}
\title{\papertitle}
\date{December 4, 2026}
\renewcommand{\paperauthors}{%
  \mbox{Xuning He\textsuperscript{1}}\quad
  \mbox{Qingyuan Shi\textsuperscript{1,2}}\quad
  \mbox{Binghuan Wang\textsuperscript{3}}\quad
  \mbox{Yu Wu\textsuperscript{1}}\quad
  \mbox{Xue Jiang\textsuperscript{4,5}}\quad
  \mbox{Yihong Dong\textsuperscript{1,\Letter}}}
\renewcommand{\paperaffiliations}{%
  \textsuperscript{1}\,Shanghai Jiao Tong University\quad
  \textsuperscript{2}\,Huazhong University of Science and Technology\\
  \textsuperscript{3}\,Nankai University\quad
  \textsuperscript{4}\,Peking University\quad
  \textsuperscript{5}\,Shanghai Qi Zhi Institute}
\newcommand{\paperrepository}{https://github.com/RISE-X-Lab/Rider}
\newcommand{\papercorrespondence}{dongyh@sjtu.edu.cn}
\renewcommand{\papercorrespondingnote}{\Letter: Corresponding author.}
\hypersetup{%
  pdftitle={\papertitle},
  pdfauthor={Xuning He, Qingyuan Shi, Binghuan Wang, Xue Jiang, Yihong Dong},
  pdfsubject={Manuscript working draft}}
\begin{document}
\makepapertitle{Rollback-capable diffusion language models (DLMs) can retract and correct erroneous tokens.
However, rolling back a single token can change hidden states at other positions.
These changes make existing key--value (KV) caches difficult to reuse directly.
Local corrections thus require full-sequence recomputation, substantially increasing inference costs.
Efficient KV caching that supports rollback is therefore key to faster decoding at lower cost.
In this paper, we propose \textcolor{PaperBlue}{\textbf{Rider, a Rollback-aware Inference method for Diffusion with Efficient Revision}}.
Rider identifies positions with consistent predictions across consecutive recomputations.
It then caches and reuses their KV states and outputs.
To keep these cached positions revisable, Rider periodically recomputes them.
It also restores local computation after token changes or rollback.
Because small confidence fluctuations can trigger frequent, ineffective rollbacks, we roll back only candidates whose maximum prediction probability drops by more than a threshold.
Together, these mechanisms preserve revision capability while reducing both per-iteration computation and the extra iterations introduced by rollback.
Across multiple models and benchmarks, Rider achieves up to a \textcolor{PaperBlue}{\textbf{\boldmath$7.50\times$ speedup}} over native decoding with 73.31\% fewer decoding steps and improves task scores over a SOTA baseline by up to \textcolor{PaperBlue}{\textbf{14.23 percentage points}}.
Speedup over native decoding reaches $7.72\times$ with long prompts, and stricter late-stage filtering cuts remaining steps by 39.1\%.
These results establish Rider as a highly efficient decoder that provides a new paradigm for accelerating rollback-capable DLMs.
}
\begin{figure}[H]
    \centering
    \includegraphics[width=\linewidth]{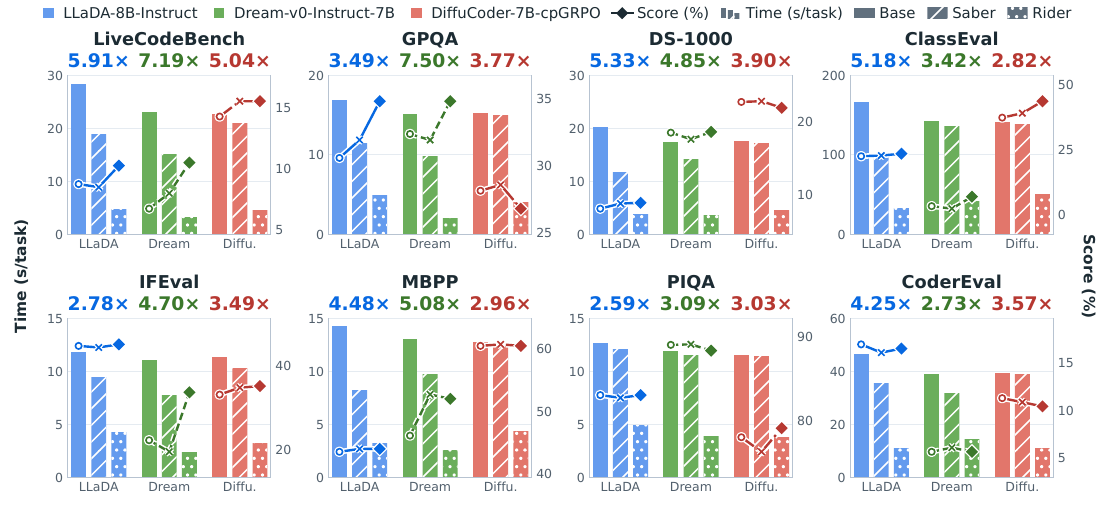}
    \caption{Performance of Base (native decoding), Saber, and Rider across models and benchmarks.}
    \label{fig:intro-performance}
\end{figure}

\section{Introduction}

Diffusion language models (DLMs) iteratively generate text and can update different positions in parallel using bidirectional context, making them an important research direction for efficient text generation.
This process also allows the model to use later context to check earlier predictions, making continued correction possible during generation.
Rollback-capable DLMs build on this potential by allowing accepted tokens to be rolled back and regenerated, reducing the effect of early errors on the final output and improving generation quality.
However, \textcolor{PaperBlue}{\textbf{rollback can change hidden states at other positions, making it difficult to reuse the existing KV cache effectively}}.
Local corrections still require repeated full-sequence recomputation.
Effective KV cache reuse that preserves the ability to correct tokens through rollback is therefore key to efficient inference in rollback-capable DLMs.

Inference cost in rollback-capable DLMs comes mainly from recomputation when KV caches cannot be reused and the extra decoding steps introduced by ineffective rollback.
Under bidirectional attention, local rollback can change hidden states at other positions, so an unchanged input token does not guarantee that its KV states remain valid.
Let $x_i^{(t)}$ denote the input token at position $i$ at step $t$, and $\mathrm{KV}_i^{(t)}$ its KV states across all layers.
Then,
\begin{equation}
x_i^{(t+1)} = x_i^{(t)}
\quad\nRightarrow\quad
\mathrm{KV}_i^{(t+1)} = \mathrm{KV}_i^{(t)}.
\label{eq:token-kv-mismatch}
\end{equation}
Existing KV caches are therefore difficult to reuse directly, and rolling back only a few tokens may still require full-sequence recomputation.
Rollback itself may also fail to produce an actual correction.
Small drops in confidence (the maximum prediction probability) can trigger rollback, but these confidence fluctuations do not necessarily indicate prediction errors.
Some positions receive the same tokens again after being rolled back.
These ineffective rollbacks add decoding steps without changing the predictions at those positions.
When they recur, the model pays repeatedly to generate the same tokens.
\textcolor{PaperBlue}{\textbf{Efficient rollback-capable inference requires effective KV cache reuse and fewer ineffective rollbacks}}, reducing both per-step computation and extra decoding steps while preserving the ability to correct tokens.

Existing work reduces recomputation through KV cache reuse across decoding steps, including Fast-dLLM~\citep{wu2025fastdllm}, dKV-Cache~\citep{ma2025dkvcache}, and dLLM-Cache~\citep{liu2026dllmcache}.
Further studies, such as d$^2$Cache~\citep{jiang2026d2cache}, SPA-Cache~\citep{sun2026spacache}, and EntropyCache~\citep{cheong2026entropycache}, improve cache updates and computation allocation.
These methods mainly target standard diffusion decoding.
For rollback-capable DLMs, Archer~\citep{he2026archer} reuses prompt KV states but still recomputes the full response at every decoding step.
To reduce ineffective rollbacks, COVER~\citep{xiang2026cover} uses context-preserving verification to limit repeated remasking that restores the same tokens.
Reusing KV states across the full context under repeated rollback while reducing ineffective rollbacks remains a key challenge for efficient inference.

In this paper, \textcolor{PaperBlue}{\textbf{we propose Rider, a Rollback-aware Inference method for Diffusion with Efficient Revision}}.
An unmasked position qualifies for KV cache reuse once its prediction streak, the number of consecutive recomputations with the same input token and top-1 prediction, reaches the stability threshold.
At each decoding step, Rider recomputes ineligible positions and those due for scheduled recomputation, reusing per-layer KV states, top-1 predictions, and confidences elsewhere.
After acceptance, Rider rolls back only candidates whose confidence drop exceeds the stage's rollback threshold.
Input changes and rollbacks invalidate affected cache entries, triggering recomputation at the next step.
These mechanisms reduce both computation per decoding step and the number of decoding steps, accelerating inference while preserving the ability to correct tokens through rollback.

To evaluate Rider's effectiveness and generalizability, we conduct extensive experiments across multiple diffusion language models, with generation times and task scores summarized in Figure~\ref{fig:intro-performance}.
\textcolor{PaperBlue}{\textbf{1)}} Compared with native decoding, Rider achieves up to a $7.50\times$ end-to-end speedup and improves accuracy by up to 11.46 percentage points on code generation, reasoning, and instruction-following tasks.
\textcolor{PaperBlue}{\textbf{2)}} We show that Rider is a model-agnostic, training-free sampling method that consistently and substantially reduces generation time across decoding configurations and benchmarks on several widely used DLMs.
\textcolor{PaperBlue}{\textbf{3)}} Ablations and controlled comparisons show that KV cache reuse reduces per-step cost and stage-aware rollback filtering reduces the number of decoding steps.
\textcolor{PaperBlue}{\textbf{4)}} Further experiments, including studies of rollback selection and sequence-length scaling, demonstrate Rider's exceptional robustness and scalability.
Overall, Rider substantially reduces inference overhead and generation time while preserving token-level rollback, significantly improving the trade-off between speed and generation quality in rollback-capable diffusion decoding.

\section{Motivation}

\begingroup
\setlength{\intextsep}{0pt}

\subsection{Prediction Stability for KV Cache Reuse}

\begin{wrapfigure}{r}{0.50\textwidth}
    \centering
    \includegraphics[width=\linewidth]{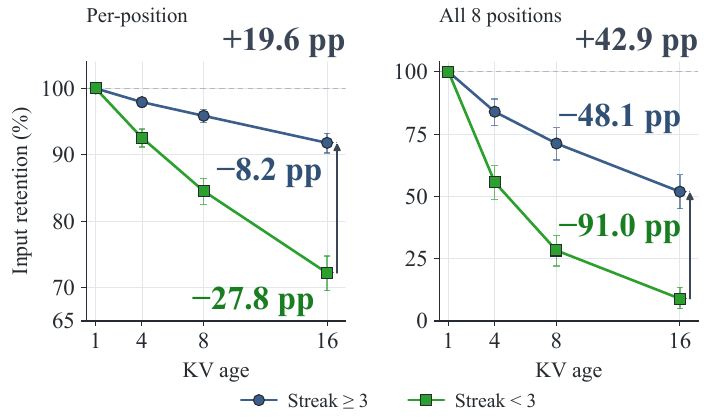}
    \captionsetup{skip=3pt}
    \caption{\textbf{Prediction streak and input retention.} The horizontal axis counts decoding steps from the checkpoint, which is step one. The panels show retention per position (left) and for all eight positions in a matched group (right). Error bars are 95\% task-bootstrap confidence intervals. Labels in pp indicate percentage-point changes from step one or gaps between groups at step 16.}
    \label{fig:motivation-stability}
\end{wrapfigure}
We aim to accelerate each decoding step by reusing KV caches.
To do so, \textcolor{PaperBlue}{\textbf{we first need to identify positions that are sufficiently stable for KV cache reuse}}.
Since the bidirectional context continues to evolve, an unchanged input token alone is insufficient to determine whether a position is stable.
We define the \emph{prediction streak} as the number of consecutive recomputations that agree on both the input token and the top-1 prediction.
At each checkpoint, we match eight positions with a prediction streak of at least three to eight with a shorter streak, pairing positions by the number of steps since acceptance of their current input token.
\emph{Input retention} requires the checkpoint token to remain unchanged throughout the interval, so retention starts at 100\%.
At step 16, the longer-streak group leads by 19.6 percentage points per position and 42.9 points for all eight jointly (Figure~\ref{fig:motivation-stability}).

This observation suggests that \textcolor{PaperBlue}{\textbf{a longer prediction streak can serve as a signal of temporary stability}}.
We therefore reuse the KV states and prediction outputs at these positions, reducing the number of positions recomputed at each step and accelerating per-step computation.
Scheduled recomputation lets Rider update these positions as the surrounding context changes.

\subsection{Reducing Ineffective Rollbacks}

\begin{wrapfigure}{r}{0.46\textwidth}
    \centering
    \includegraphics[width=\linewidth]{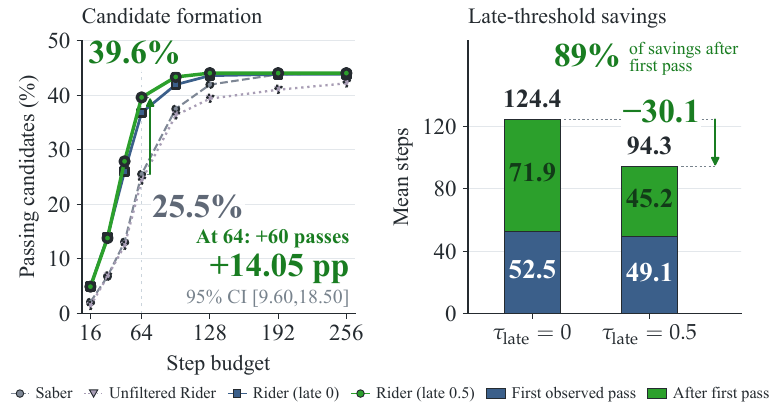}
    \captionsetup{skip=3pt}
    \caption{\textbf{Candidate formation and subsequent decoding.} The left panel shows the share of Mostly Basic Python Problems (MBPP)~\citep{austin2021mbpp} whose current provisional candidate passes at each step budget. Unfiltered Rider uses KV cache reuse with Saber's rollback rule. The right panel shows mean steps before and after the first observed pass for the 181 tasks passed by both schedules. Both schedules use a zero early threshold.}
    \label{fig:motivation-rollback}
\end{wrapfigure}
Beyond reducing per-step computation through KV cache reuse, we also \textcolor{PaperBlue}{\textbf{aim to reduce the extra decoding steps introduced by rollback}}.
Rollback is intended to correct erroneous tokens, but ineffective rollbacks regenerate the same token and add decoding steps without changing the generated output.
Particularly late in decoding, a provisional candidate may already satisfy the task requirements while decoding continues.
We therefore examine whether these additional decoding steps are necessary and whether rollback filtering can reduce them.
For offline testing, we form a \emph{provisional candidate} by filling the remaining masked positions with their current top-1 predictions. A candidate passes if it satisfies the task's tests. We record the first observed pass at a sampled step budget or at the final output.
At 64 steps, full Rider yields 60 more passing candidates than Saber on 427 MBPP tasks, a gain of 14.05 percentage points (Figure~\ref{fig:motivation-rollback}, left).
We also compare a zero rollback threshold throughout decoding with a threshold that starts at zero and rises to 0.5 in the late stage. Of the 30.1 mean steps saved, 89\% occur after the first observed pass (Figure~\ref{fig:motivation-rollback}, right).
This suggests that additional decoding steps can still be reduced after a passing candidate has formed, and that late-stage rollback should be more selective.
Based on this observation, we use Saber's per-step rollback quota as an upper bound and apply rollback filtering based on how much the candidates' confidence has dropped~\citep{dong2026saber}.
This can reduce repeated rollbacks triggered by small fluctuations and focus them on positions where they are more likely to yield an effective correction, thereby reducing extra decoding steps.
\par
\endgroup

\section{Related Work}

Prior work on KV cache reuse mainly targets standard diffusion decoding without explicit rollback of accepted tokens, studying which states to reuse and when to update them.
Block Diffusion~\citep{arriola2025blockdiffusion}, Fast-dLLM~\citep{wu2025fastdllm}, and Fast-dLLM v2~\citep{wu2025fastdllmv2} reuse computation across decoding steps through blockwise generation or hierarchical caching.
dKV-Cache~\citep{ma2025dkvcache}, dLLM-Cache~\citep{liu2026dllmcache}, and d$^2$Cache~\citep{jiang2026d2cache} reduce recomputation through delayed caching and fine-grained position selection, focusing updates on positions that need recomputation.
Elastic-Cache~\citep{nguyentri2025elasticcache}, SPA-Cache~\citep{sun2026spacache}, and EntropyCache~\citep{cheong2026entropycache} guide update timing and computation allocation using attention changes, low-dimensional proxies, or prediction entropy while reducing decision overhead.
Sparse-dLLM~\citep{song2025sparsedllm} and MaskKV~\citep{huang2025maskkv} reduce cache size through eviction, while dLLM-KVQ~\citep{tai2026dllmkvq} applies low-bit quantization.
LaCache~\citep{chen2026lacache} and Flash-dLLM~\citep{nguyentri2026flashdllm} lower execution overhead through operator reuse, kernel fusion, and memory access optimization.
Rollback-capable DLMs, however, can revise accepted tokens and alter hidden states elsewhere, complicating KV cache reuse.
Archer~\citep{he2026archer} reuses prompt KV states but recomputes the full response at every step.
Rider uses prediction stability for position-level KV cache reuse across the full context, with scheduled recomputation and local recomputation after rollback keeping cached positions revisable.

Rollback-capable DLMs spend extra decoding steps correcting errors, but ineffective rollbacks regenerate the same token.
ReMDM~\citep{wang2025remdm} controls rollback frequency through probability schedules, while WINO~\citep{hong2025wino} and Saber~\citep{dong2026saber} combine parallel acceptance with rollback to reduce decoding steps.
CoDR~\citep{wu2026codr} selects correction positions using confidence changes and lowers detection overhead through partitioned probing.
Fewer steps can compromise quality, while detection and regeneration add computation.
A subsequent evaluation reports limited quality gains for several confidence-based rollback methods under short-block, greedy decoding, with smaller benefits after accounting for wall-clock overhead~\citep{frkovic2026reevaluating}.

Rider combines KV cache reuse with rollback filtering to reduce both recomputation and the extra decoding steps caused by ineffective rollbacks.
To the best of our knowledge, Rider is \textcolor{PaperBlue}{\textbf{the first method to enable position-level KV cache reuse}} across the full context in rollback-capable DLMs while retaining token-level rollback throughout decoding.

\begin{figure}[!t]
    \centering
    \includegraphics[width=\linewidth]{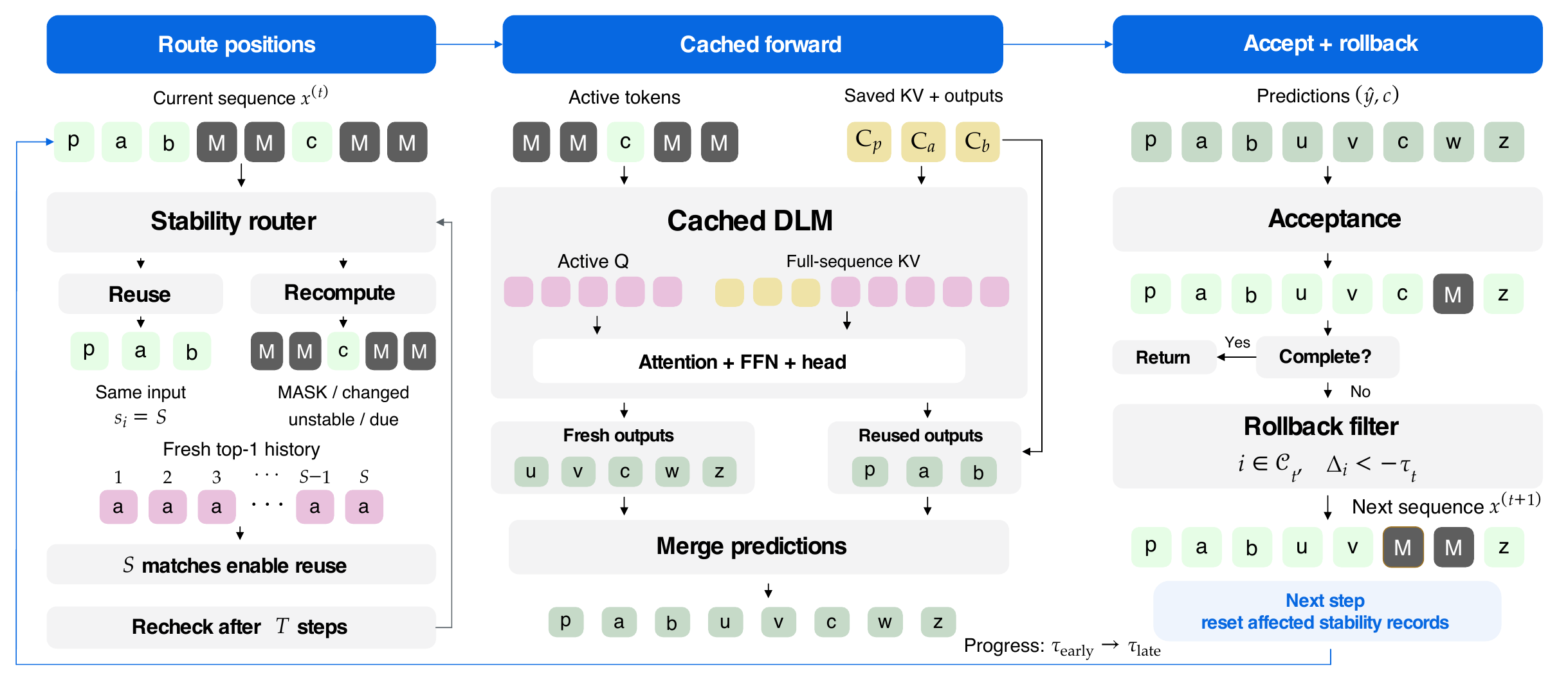}
    \caption{\textbf{One Rider decoding step.} The router uses prediction streak $s_i$, stability threshold $S$, and recomputation interval $T$ to select active positions $\mathcal A_t$. The cached forward pass merges top-1 predictions $\hat y_i^{(t)}$ and confidences $c_i^{(t)}$. Acceptance fills masked positions (M). The filter rolls back candidates $i\in\mathcal C_t$ with confidence change $\Delta_i^{(t)}<-\tau_t$. The late stage starts when decoding progress $g_t$ reaches the switch point $\rho$.}
    \label{fig:method-overview}
\end{figure}

\section{Method}

Figure~\ref{fig:method-overview} and Algorithm~\ref{alg:rider} summarize Rider's position-level KV cache reuse and rollback filtering.

\subsection{KV Cache Reuse}

Let $f_\theta$ be the masked DLM with parameters $\theta$. At decoding step $t$, its input $x^{(t)}$ concatenates a fixed prompt $p$ of length $P$ and a response of length $L$ initialized to \texttt{[MASK]}. The full sequence length is $N=P+L$.
The prediction streak $s_i$ at position $i$ increments when consecutive recomputations agree on the input token and top-1 prediction. It is capped at the stability threshold $S$ and restarts at one when either changes. Masked positions have $s_i=0$, and reuse leaves $s_i$ unchanged.

Let $u_i$ and $r_i$ be the input token and step recorded at the most recent recomputation of position $i$.
With recomputation interval $T$, Rider recomputes the \emph{active positions}
\begin{equation}
\mathcal A_t =
\bigl\{i \mid
x_i^{(t)} = \texttt{[MASK]}
\;\lor\; x_i^{(t)} \ne u_i
\;\lor\; s_i < S
\;\lor\; t-r_i \ge T
\bigr\}.
\label{eq:active-positions}
\end{equation}
The first step recomputes all positions. Scheduled recomputation can return a position directly to reuse if its top-1 prediction is unchanged. A changed prediction brings the position back to per-step recomputation until its streak reaches $S$ again.

At layer $\ell$, Rider recomputes the active rows and replaces their entries in the full-sequence KV cache $\mathsf{KV}$. For one attention head, $Q_{\mathcal A_t,t}^{(\ell)}$ is the active query matrix, and $\bar K_t^{(\ell)}$ and $\bar V_t^{(\ell)}$ are the resulting full-sequence key and value matrices.
Active queries attend to all positions. Scaled dot-product attention~\citep{vaswani2017attention} gives the active outputs $O_{\mathcal A_t,t}^{(\ell)}$.
\begin{equation}
O_{\mathcal A_t,t}^{(\ell)}
= \operatorname{softmax}\left(
\frac{Q_{\mathcal A_t,t}^{(\ell)}
      (\bar K_t^{(\ell)})^\top}{\sqrt{d_k}}
\right)\bar V_t^{(\ell)},
\label{eq:cached-attention}
\end{equation}
where $d_k$ is the key dimension per head. Rotary position embedding (RoPE) uses original absolute positions, and Rider caches keys after rotation~\citep{su2021roformer}.
Positions outside $\mathcal A_t$ reuse their KV states, top-1 predictions, and confidences, skipping projections, attention queries, feed-forward networks (FFNs), and the output head.

After each step, an input change or rollback resets $s_i$ to zero and clears $u_i$ and $r_i$, including when a position is accepted and rolled back in the same step.
Even during scheduled recomputation, cached KV states elsewhere make the forward pass an approximation to full-sequence recomputation.

\subsection{Reducing Ineffective Rollbacks}

Rider uses Saber's released greedy, single-block decoder~\citep{dong2026saber,dong2026sabercode}. Saber accepts masked positions whose confidence exceeds the mean of recorded acceptance confidences. If too few qualify, it selects the most confident masked positions up to the acceptance floor. Saber's per-step rollback quota $k_t$ caps Rider's rollbacks. We describe LLaDA here and give the Dream and DiffuCoder ranking in Appendix~\ref{app:decoding-metrics}.
At active position $i$, let $\tilde p_\theta(v\mid x^{(t)})_i$ be the cached forward pass probability of token $v$ in the model vocabulary $\mathcal V$. The top-1 prediction $\hat y_i^{(t)}$ is the most probable token at an active position and the cached prediction elsewhere. Its confidence $c_i^{(t)}$ and signed change $\Delta_i^{(t)}$ are
\begin{equation}
\begin{aligned}
c_i^{(t)}
&=
\begin{cases}
\max_{v\in\mathcal V} \tilde p_\theta(v\mid x^{(t)})_i, & i\in\mathcal A_t,\\
c_i^{(t-1)}, & i\notin\mathcal A_t,
\end{cases}\\
\Delta_i^{(t)} &= c_i^{(t)}-c_i^{(t-1)}.
\end{aligned}
\label{eq:confidence-decline}
\end{equation}
Each recomputation takes the maximum independently, so successive confidences can refer to different token IDs. The confidence history used to compute $\Delta_i^{(t)}$ starts at $c_i^{(0)}=0$ and persists through rollback. Saber tracks acceptance confidences separately in its decoding state. Among prediction outputs, Rider caches only top-1 token IDs and scalar confidences.

After acceptance, Rider ranks unmasked response positions by increasing $\Delta_i^{(t)}$ and takes up to $k_t$ as rollback candidates $\mathcal C_t$. For rollback threshold $\tau_t\ge0$, Rider resets positions in the rollback set to \texttt{[MASK]}.
\begin{equation}
\mathcal R_t =
\bigl\{i\in\mathcal C_t \mid \Delta_i^{(t)}<-\tau_t\bigr\}
\label{eq:rollback-filter}
\end{equation}
Filtered candidates leave their quota slots unused, so a step can end with no rollbacks. If acceptance completes the response, decoding ends before rollback. Reused positions have $\Delta_i^{(t)}=0$ and can become eligible for rollback again only after recomputation.

Let $\mathcal B_t$ be the committed response positions before acceptance at step $t$. Progress $g_t$ is the historical maximum of the committed fraction over all $L$ response positions, with $u$ indexing decoding steps. The stage switches from threshold $\tau_{\mathrm{early}}$ to $\tau_{\mathrm{late}}$ when $g_t\ge\rho$.
\begin{equation}
g_t = \max_{1\le u\le t}\frac{|\mathcal B_u|}{L},
\qquad
\tau_t =
\begin{cases}
\tau_{\mathrm{early}}, & g_t<\rho,\\
\tau_{\mathrm{late}}, & g_t\ge\rho.
\end{cases}
\label{eq:rollback-schedule}
\end{equation}
Using the historical maximum keeps the decoder in the late stage after rollback.

\begin{algorithm}[H]
\caption{Rider: KV cache reuse and stage-aware rollback filtering}
\label{alg:rider}
\small
\renewcommand{\algorithmicrequire}{\textbf{Input:}}
\renewcommand{\algorithmicensure}{\textbf{Output:}}
\begin{algorithmic}[1]
\REQUIRE Model $f_\theta$, prompt $p$, response length $L$
\REQUIRE Stability threshold $S$, recomputation interval $T$, thresholds $\tau_{\mathrm{early}},\tau_{\mathrm{late}}$, switch point $\rho$
\ENSURE Generated response
\STATE $x\gets[p;\texttt{[MASK]}^L]$; \quad $c^{\mathrm{prev}}\gets0$; \quad $g_0\gets0$
\STATE Initialize KV caches $\mathsf{KV}$, stability records, and Saber's decoding state
\FOR{$t=1,2,\ldots$}
    \STATE Select $\mathcal A_t$ using Eq.~\eqref{eq:active-positions}
    \STATE $(\hat y,c,\mathsf{KV})\gets\operatorname{CachedForward}(f_\theta,x,\mathcal A_t,\mathsf{KV})$
    \STATE Update prediction streaks and last recomputation records on $\mathcal A_t$
    \STATE $\Delta\gets c-c^{\mathrm{prev}}$; \quad $c^{\mathrm{prev}}\gets c$
    \STATE Determine $g_t$ and $\tau_t$ before acceptance using Eq.~\eqref{eq:rollback-schedule}
    \STATE Apply Saber's acceptance rule and obtain rollback quota $k_t$
    \IF{the response is complete}
        \STATE \textbf{return} the response
    \ENDIF
    \STATE $\mathcal C_t\gets$ up to $k_t$ unmasked response positions with the smallest $\Delta_i$
    \STATE $\mathcal R_t\gets\{i\in\mathcal C_t\mid\Delta_i<-\tau_t\}$
    \STATE $x_i\gets\texttt{[MASK]}$ for $i\in\mathcal R_t$
    \STATE Reset stability records at positions with changed inputs or rollback events
\ENDFOR
\end{algorithmic}
\smallskip
\noindent $\operatorname{CachedForward}$ recomputes the KV states, top-1 predictions $\hat y$, and confidences $c$ at active positions and reuses the cached values elsewhere. The pseudocode omits the step superscripts for the current values.
\end{algorithm}
\FloatBarrier
\ifdim\dimexpr\pagegoal-\pagetotal\relax<105pt
  \newpage
\fi

\section{Experiments}

We evaluate Rider on LLaDA-8B-Instruct~\citep{nie2025llada} across LiveCodeBench, MBPP, GPQA, and DS-1000~\citep{jain2024livecodebench,austin2021mbpp,rein2023gpqa,lai2023ds1000}. We compare with native LLaDA decoding, the cache-based methods Fast-dLLM~\citep{wu2025fastdllm}, dKV-Cache~\citep{ma2025dkvcache}, and dLLM-Cache~\citep{liu2026dllmcache}, and the rollback-capable decoders Saber~\citep{dong2026saber} and Archer~\citep{he2026archer}, which reuses prompt KV states. For code generation, Pass@1 is the percentage of tasks for which the single generated program passes all tests~\citep{kulal2019spoc,chen2021evaluating}. DS-1000 also checks API usage constraints. Speedup is the ratio of baseline generation time to the method's generation time. Appendix~\ref{app:experiment-settings} details the benchmarks and timing protocol.

\subsection{Main Results}
\label{sec:exp-main}

\begin{table}[!ht]
  \centering
  \caption{Comparison with DLM sampling and cache baselines on LLaDA-8B-Instruct.
    The best and second-best values in each column are \textbf{bolded} and \underline{underlined}, respectively. Ties share ranks.}
  \label{tab:exp-main}
  \fontsize{7.3pt}{9.5pt}\selectfont
  \renewcommand{\arraystretch}{0.94}
  \setlength{\tabcolsep}{0.85pt}
  \newcommand{\metrichead}[1]{{\fontsize{7pt}{9pt}\selectfont #1}}
  \newcommand{\compactmethod}[1]{\mbox{\fontsize{6.4pt}{8.5pt}\selectfont #1}}
  \begin{tabular*}{\linewidth}{@{\extracolsep{\fill}}l*{16}{c}@{}}
    \toprule
     & \multicolumn{4}{c}{\textbf{LiveCodeBench}}
     & \multicolumn{4}{c}{\textbf{MBPP}}
     & \multicolumn{4}{c}{\textbf{GPQA}}
     & \multicolumn{4}{c}{\textbf{DS-1000}} \\
    \cmidrule(lr){2-5}\cmidrule(lr){6-9}\cmidrule(lr){10-13}\cmidrule(l){14-17}
    Method
     & \metrichead{Pass@1} & \metrichead{ms/step} & \metrichead{Steps} & \metrichead{Spd.}
     & \metrichead{Pass@1} & \metrichead{ms/step} & \metrichead{Steps} & \metrichead{Spd.}
     & \metrichead{Acc.} & \metrichead{ms/step} & \metrichead{Steps} & \metrichead{Spd.}
     & \metrichead{Pass@1} & \metrichead{ms/step} & \metrichead{Steps} & \metrichead{Spd.} \\
    \midrule
    \multicolumn{17}{@{}l@{}}{\itshape\color{PaperMuted} Standard diffusion decoding} \\
    LLaDA & 8.75 & 110.6 & 256.00 & 1.00$\times$ & 43.56 & 55.9 & 256.00 & 1.00$\times$ & 30.58 & 65.9 & 256.00 & 1.00$\times$ & 8.10 & 79.2 & 256.00 & 1.00$\times$ \\
    \midrule
    \multicolumn{17}{@{}l@{}}{\itshape\color{PaperMuted} Efficient diffusion decoding} \\
    \compactmethod{Fast-dLLM\,+Cache}
     & 7.75 & 50.2 & 256.00 & 2.20$\times$
     & 44.50 & 45.6 & 256.00 & 1.23$\times$
     & 30.13 & 46.0 & 256.00 & 1.43$\times$
     & 6.40 & 46.2 & 256.00 & 1.71$\times$ \\
    \compactmethod{Fast-dLLM\,+Parallel}
     & 8.25 & 50.7 & \textbf{\boldmath 94.81} & \underline{5.90$\times$}
     & 40.05 & 45.2 & \textbf{\boldmath 73.63} & \underline{4.30$\times$}
     & 31.03 & 46.6 & \textbf{\boldmath 124.38} & \underline{2.91$\times$}
     & 6.80 & 48.3 & \textbf{\boldmath 49.86} & \textbf{\boldmath 8.41$\times$} \\
    \compactmethod{dKV-Cache-Decode}
     & \underline{10.00} & 70.4 & 256.00 & 1.57$\times$
     & \textbf{\boldmath 45.90} & 50.1 & 256.00 & 1.11$\times$
     & 29.69 & 53.1 & 256.00 & 1.24$\times$
     & \underline{8.90} & 58.5 & 256.00 & 1.35$\times$ \\
    \compactmethod{dKV-Cache-Greedy}
     & 2.00 & 83.3 & 256.00 & 1.33$\times$
     & 23.19 & 48.1 & 256.00 & 1.16$\times$
     & 25.00 & 55.3 & 256.00 & 1.19$\times$
     & 5.30 & 63.9 & 256.00 & 1.24$\times$ \\
    dLLM-Cache
     & \underline{10.00} & \underline{44.9} & 256.00 & 2.46$\times$
     & \underline{44.73} & \underline{35.6} & 256.00 & 1.57$\times$
     & 22.77 & \underline{37.2} & 256.00 & 1.77$\times$
     & \textbf{\boldmath 9.30} & \underline{39.1} & 256.00 & 2.03$\times$ \\
    \midrule
    \multicolumn{17}{@{}l@{}}{\itshape\color{PaperMuted} Rollback-capable decoding} \\
    Saber & 8.50 & 114.7 & 163.70 & 1.51$\times$ & 44.03 & 55.0 & 148.87 & 1.75$\times$ & 31.92 & 65.4 & 174.34 & 1.48$\times$ & 8.80 & 74.5 & 156.55 & 1.74$\times$ \\
    Archer
     & 9.50 & 63.9 & 165.78 & 2.68$\times$
     & 42.86 & 43.5 & 149.68 & 2.20$\times$
     & \underline{33.04} & 47.1 & 174.75 & 2.05$\times$
     & 8.60 & 48.9 & 155.94 & 2.66$\times$ \\
    \noalign{%
      \vbox to 0pt{%
        \color{CacheBlue!55!white}%
        \hrule width \linewidth height \dimexpr
          (\ht\csname @arstrutbox\endcsname+\dp\csname @arstrutbox\endcsname)\relax
        \vss
      }%
    }
    \textcolor{PaperBlue}{\textbf{Rider}} & \textbf{\boldmath 10.25} & \textbf{\boldmath 44.3} & \underline{108.17} & \textbf{\boldmath 5.91$\times$} & 44.03 & \textbf{\boldmath 33.6} & \underline{94.81} & \textbf{\boldmath 4.48$\times$} & \textbf{\boldmath 34.82} & \textbf{\boldmath 35.5} & \underline{136.15} & \textbf{\boldmath 3.49$\times$} & \underline{8.90} & \textbf{\boldmath 34.4} & \underline{110.46} & \underline{5.33$\times$} \\
    \bottomrule
  \end{tabular*}
\end{table}

Table~\ref{tab:exp-main} shows that Rider improves the trade-off between task quality and generation time on LLaDA. Rider takes fewer decoding steps and has lower per-step latency than native decoding and Saber on all four benchmarks. It raises Pass@1 over both decoders on LiveCodeBench and DS-1000 and improves accuracy on GPQA. On MBPP, Rider matches Saber at 44.03\% Pass@1 while reducing the mean step count from 148.87 to 94.81. The broader LLaDA suite (Appendix~\ref{app:llada-results}) shows consistent time savings, with quality changes that vary by task. 
\FloatBarrier

\subsection{Efficiency Across Model Backbones}
\label{sec:exp-backbone-efficiency}

Across three backbones and four benchmarks, Rider reduces decoding steps and per-step latency relative to native decoding (Base) and Saber (Table~\ref{tab:backbone-efficiency}). On GPQA, lower per-step latency accounts for more of the speedup over Saber on LLaDA, and fewer decoding steps contribute more on Dream. Rider matches or exceeds both baselines on LiveCodeBench. On GPQA and DS-1000, Rider outperforms both on LLaDA and Dream and scores lower on DiffuCoder. Appendix~\ref{app:backbone-results} reports all eight benchmarks.

\noindent
\begin{minipage}{\linewidth}
  \centering
  \captionsetup{type=table}
  \caption{Quality and decoding efficiency across backbones. Spd. is relative to Base.}
  \label{tab:backbone-efficiency}
  \fontsize{7.3pt}{9.5pt}\selectfont
  \renewcommand{\arraystretch}{0.94}
  \setlength{\tabcolsep}{0.85pt}
  \newcommand{\metrichead}[1]{{\fontsize{7pt}{9pt}\selectfont #1}}
  \begin{tabular*}{\linewidth}{@{\extracolsep{\fill}}cc*{16}{c}@{}}
    \toprule
    & & \multicolumn{4}{c}{\textbf{LiveCodeBench}}
    & \multicolumn{4}{c}{\textbf{MBPP}}
    & \multicolumn{4}{c}{\textbf{GPQA}}
    & \multicolumn{4}{c}{\textbf{DS-1000}} \\
    \cmidrule(lr){3-6}\cmidrule(lr){7-10}\cmidrule(lr){11-14}\cmidrule(l){15-18}
    Model & Decoder
     & \metrichead{Pass@1} & \metrichead{ms/step} & \metrichead{Steps} & \metrichead{Spd.}
     & \metrichead{Pass@1} & \metrichead{ms/step} & \metrichead{Steps} & \metrichead{Spd.}
     & \metrichead{Acc.} & \metrichead{ms/step} & \metrichead{Steps} & \metrichead{Spd.}
     & \metrichead{Pass@1} & \metrichead{ms/step} & \metrichead{Steps} & \metrichead{Spd.} \\
    \midrule
    \multirow{3}{*}{\shortstack{LLaDA-8B-\\Instruct}} & Base & 8.75 & 110.6 & 256.00 & 1.00$\times$ & 43.56 & 55.9 & 256.00 & 1.00$\times$ & 30.58 & 65.9 & 256.00 & 1.00$\times$ & 8.10 & 79.2 & 256.00 & 1.00$\times$ \\
     & Saber & 8.50 & 114.7 & 163.70 & 1.51$\times$ & \textbf{44.03} & 55.0 & 148.87 & 1.75$\times$ & 31.92 & 65.4 & 174.34 & 1.48$\times$ & 8.80 & 74.5 & 156.55 & 1.74$\times$ \\
     & \textbf{Rider} & \textbf{10.25} & \textbf{44.3} & \textbf{108.17} & \textbf{5.91}$\times$ & \textbf{44.03} & \textbf{33.6} & \textbf{94.81} & \textbf{4.48}$\times$ & \textbf{34.82} & \textbf{35.5} & \textbf{136.15} & \textbf{3.49}$\times$ & \textbf{8.90} & \textbf{34.4} & \textbf{110.46} & \textbf{5.33}$\times$ \\
    \midrule
    \multirow{3}{*}{\shortstack{Dream-v0-\\Instruct-7B}} & Base & 6.75 & 90.4 & 256.00 & 1.00$\times$ & 46.14 & 50.9 & 256.00 & 1.00$\times$ & 32.37 & 59.2 & 256.00 & 1.00$\times$ & 18.50 & 68.1 & 256.00 & 1.00$\times$ \\
     & Saber & 8.00 & 89.9 & 168.00 & 1.53$\times$ & \textbf{52.69} & 50.5 & 192.84 & 1.34$\times$ & 31.92 & 58.0 & 168.56 & 1.55$\times$ & 17.60 & 65.3 & 217.28 & 1.23$\times$ \\
     & \textbf{Rider} & \textbf{10.50} & \textbf{37.8} & \textbf{85.00} & \textbf{7.19}$\times$ & 51.99 & \textbf{30.3} & \textbf{84.77} & \textbf{5.08}$\times$ & \textbf{34.82} & \textbf{29.6} & \textbf{68.32} & \textbf{7.50}$\times$ & \textbf{18.60} & \textbf{33.0} & \textbf{109.12} & \textbf{4.85}$\times$ \\
    \midrule
    \multirow{3}{*}{\shortstack{DiffuCoder-\\7B-cpGRPO}} & Base & 14.25 & 89.0 & 256.00 & 1.00$\times$ & 60.42 & 49.9 & 256.00 & 1.00$\times$ & 28.13 & 59.6 & 256.00 & 1.00$\times$ & 22.70 & 68.7 & 256.00 & 1.00$\times$ \\
     & Saber & \textbf{15.50} & 88.9 & 236.38 & 1.08$\times$ & \textbf{60.66} & 49.7 & 248.74 & 1.03$\times$ & \textbf{28.57} & 59.5 & 250.75 & 1.02$\times$ & \textbf{22.80} & 68.6 & 249.46 & 1.03$\times$ \\
     & \textbf{Rider} & \textbf{15.50} & \textbf{37.7} & \textbf{119.81} & \textbf{5.04}$\times$ & 60.42 & \textbf{31.0} & \textbf{139.06} & \textbf{2.96}$\times$ & 26.79 & \textbf{32.5} & \textbf{124.29} & \textbf{3.77}$\times$ & 21.90 & \textbf{34.0} & \textbf{132.55} & \textbf{3.90}$\times$ \\
    \bottomrule
  \end{tabular*}
\end{minipage}

\begingroup
\setlength{\intextsep}{3pt plus 1pt minus 1pt}

\par
\ifdim\dimexpr\pagegoal-\pagetotal\relax<52pt
  \newpage
\fi
\subsection{Execution Savings from KV Cache Reuse}
\label{sec:exp-fixed-trajectory}

\begin{wrapfigure}{r}{0.50\textwidth}
  \centering
  \includegraphics[width=\linewidth]{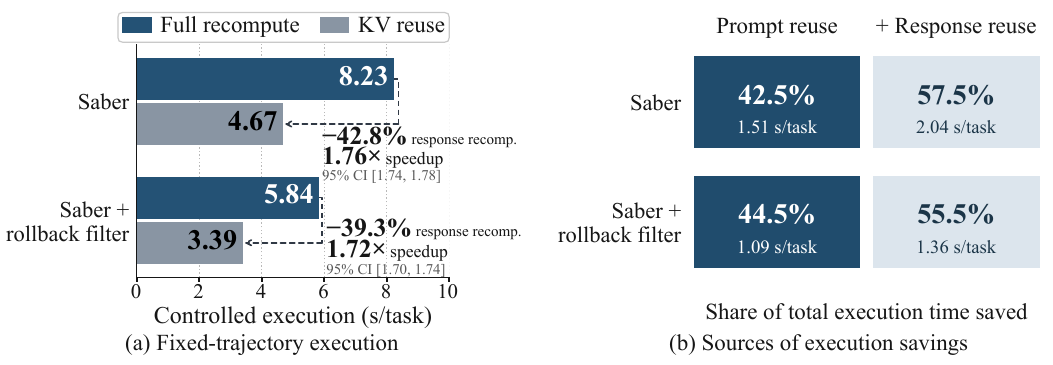}
  \captionsetup{justification=raggedright}
  \caption{(a) Execution time for full recomputation and for prompt-and-response KV cache reuse on fixed Saber trajectories. Annotations give the reduction in response-position recomputations and the speedup with its 95\% confidence interval. (b) Shares of total time saved by prompt KV cache reuse and by adding response KV cache reuse.}
  \label{fig:exp-fixed-trajectory}
\end{wrapfigure}
We measure the execution savings of KV cache reuse by replaying Saber trajectories with and without rollback filtering. For each trajectory, we compare full recomputation, prompt-only KV cache reuse, and combined prompt-and-response KV cache reuse, all using the recorded inputs and rollback events through the same stopping step. KV cache reuse lowers execution time on both workloads, including the shorter trajectories produced by rollback filtering (Figure~\ref{fig:exp-fixed-trajectory}a). The two reuse modes recompute the same prompt positions at each step (Appendix~\ref{app:mechanism-protocols}), so the timing difference measures the additional savings from reusing response KV states. Response KV cache reuse accounts for over half of the total savings on both workloads~(Figure~\ref{fig:exp-fixed-trajectory}b).

\par
\ifdim\dimexpr\pagegoal-\pagetotal\relax<153pt
  \newpage
\fi
\subsection{Decoding Decisions under KV Cache Reuse}
\label{sec:exp-kv-decisions}

\begin{wrapfigure}{r}{0.50\textwidth}
  \centering
  \includegraphics[width=\linewidth]{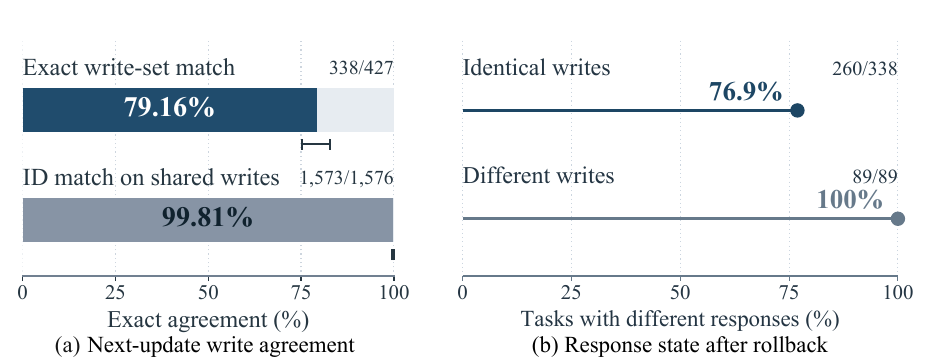}
  \captionsetup{justification=raggedright}
  \caption{(a) Exact agreement of writes (accepted position and token ID pairs), and token-ID agreement among positions accepted by both runs. (b) Percentage of tasks with different response token sequences after that step's rollback, grouped by write-set agreement.}
  \label{fig:exp-kv-decisions}
\end{wrapfigure}
Rolling back a token changes the context available to other positions even when their input tokens remain fixed. From a shared post-rollback checkpoint, we compare one decoding step using full-sequence KV recomputation with one using Rider's KV cache reuse. Both runs use the same active query positions and apply Saber's acceptance and rollback rules independently. A \emph{write} is a MASK-to-token acceptance, recorded as a (position, token ID) pair before rollback. The runs agree on the full write set for 338 of 427 tasks and on the token ID at 1,573 of 1,576 positions written by both runs (Figure~\ref{fig:exp-kv-decisions}a). Most write disagreements involve which positions are selected (Appendix~\ref{app:additional-decoding-results}). Even when write sets match, the runs end the step with different response token sequences on 260 of 338 tasks (Figure~\ref{fig:exp-kv-decisions}b).

\par
\ifdim\dimexpr\pagegoal-\pagetotal\relax<153pt
  \newpage
\fi
\subsection{Effect of the Late-Stage Rollback Threshold}
\label{sec:exp-late-rollback}

\begin{wrapfigure}{r}{0.50\textwidth}
  \centering
  \includegraphics[width=\linewidth]{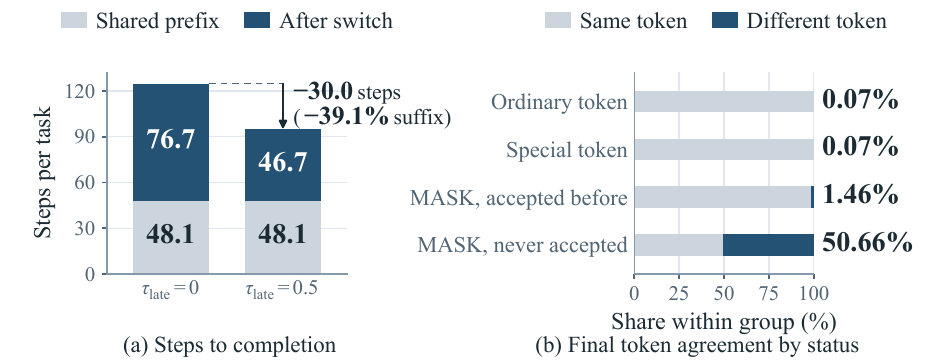}
  \captionsetup{justification=raggedright}
  \caption{(a) Steps in the shared prefix and after switching to each late-stage rollback threshold. (b) Agreement of final token IDs between the two runs, grouped by position status at the switch. Percentages at right are disagreement rates within each group.}
  \label{fig:exp-late-rollback}
\end{wrapfigure}
We vary $\tau_{\mathrm{late}}$ after a shared early trajectory, so the response, cache, and decoder history match at the switch. Both branches use the same cache and candidate ranking rules. Increasing $\tau_{\mathrm{late}}$ from 0 to 0.5 reduces the mean number of steps after the switch from 76.7 to 46.7 (Figure~\ref{fig:exp-late-rollback}a). Mean rollbacks after the switch drop from approximately 109 to 19 per task, while aggregate Pass@1 remains similar (Appendix~\ref{app:additional-decoding-results}). At the switch, a position holds either an ordinary or special committed token, or it is masked with or without an earlier acceptance. Special tokens are designated by the tokenizer. The groups stay fixed during the continuation. Final token IDs differ at 0.07\% of positions in each committed group, 1.46\% of masked positions previously accepted, and 50.66\% of masked positions never accepted (Figure~\ref{fig:exp-late-rollback}b).
\par
\ifdim\dimexpr\pagegoal-\pagetotal\relax<150pt
  \newpage
\fi
\subsection{Why Do Rollback Thresholds Vary by Stage?}
\label{sec:exp-stage-filter}

\begin{wrapfigure}{r}{0.50\textwidth}
  \centering
  \includegraphics[width=\linewidth]{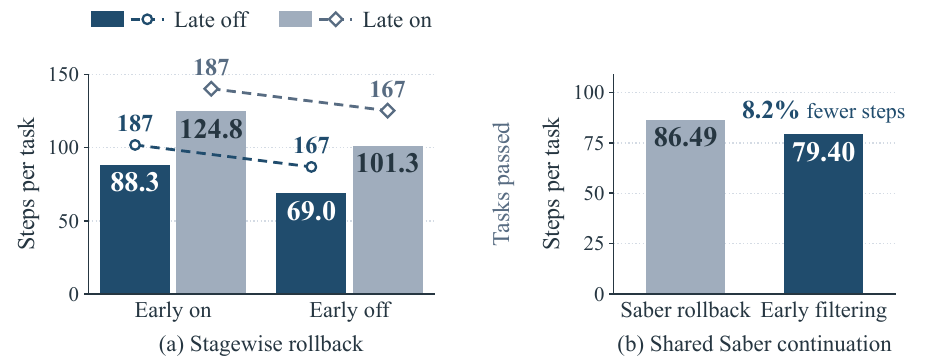}
  \captionsetup{justification=raggedright}
  \caption{(a) Bars show mean steps per task, and markers show the number of tasks passed, with rollback enabled or disabled in each stage. (b) Steps after switching to full-recomputation Saber, following a prefix with Saber's rollback rule or Rider's early-stage rollback filter.}
  \label{fig:exp-stage-filter}
\end{wrapfigure}
We vary early and late rollback independently. In Figure~\ref{fig:exp-stage-filter}a, \emph{on} uses $\tau_t=0$, allowing candidates with a confidence drop, and \emph{off} uses $\tau_t=1$, disabling rollback. Enabling early rollback raises the number of passing tasks from 167 to 187 under both late-stage settings. For either early-stage setting, disabling late rollback reduces decoding steps with the same number of passing tasks. We then compare prefixes that use KV cache reuse with either Saber's rollback rule or Rider's early-stage rollback filter ($\tau_{\mathrm{early}}=0$). At each run's first stage switch, full-recomputation Saber continues from the saved tokens and confidence history. Early-stage rollback filtering reduces the mean Saber continuation from 86.49 to 79.40 steps (Figure~\ref{fig:exp-stage-filter}b). It also reduces the steps required to reach the stage switch and yields a higher final Pass@1 in this comparison (Appendix~\ref{app:additional-decoding-results}).
\par
\endgroup

\section{Conclusion}
We present Rider, a training-free method for accelerating rollback-capable diffusion language models. Rider reuses KV states where the input token and top-1 prediction agree across consecutive recomputations and requires larger confidence drops for late-stage rollbacks. Across model backbones, Rider reduces generation time and improves task scores over Saber on the main code generation and reasoning benchmarks. Our analysis identifies two sources of the speedup. KV cache reuse lowers the cost of each decoding step, and stage-aware rollback filtering reduces the number of decoding steps by limiting late-stage rollbacks. Together, these mechanisms accelerate diffusion decoding while preserving early-stage rollback.

\FloatBarrier
\bibliographystyle{plainnat}
\begingroup
  \let\paperurlbreaks\UrlBreaks
  \def\UrlBreaks{\paperurlbreaks\do\0\do\1\do\2\do\3\do\4\do\5\do\6\do\7\do\8\do\9\do\a\do\b\do\c\do\d\do\e\do\f}
  \bibliography{references}
\endgroup
\clearpage
\appendix
\paperappendixcontents
\section{Theoretical Analysis}
\label{app:theory}

Rider controls two costs of rollback-capable decoding. Stability-guided reuse reduces the number of positions recomputed per decoding step, and selective rollback reduces the number of token writes needed to complete the response. We characterize the decision margins that make reuse and filtering robust, then relate these mechanisms to decoding cost and task quality.

\subsection{KV Cache Design and Efficiency}
\label{app:theory-kv-efficiency}

In causal autoregressive decoding, appending a token leaves the representations of earlier positions unchanged. Bidirectional DLMs instead allow a change at one position to affect hidden states throughout the sequence. Approximate caches exploit the resulting variation in how quickly different positions change. Fast-dLLM reuses KV states across steps within a decoding block, dKV-Cache delays caching until after a newly accepted position has been recomputed with its unmasked token as input, and dLLM-Cache uses representation similarity to select response positions for recomputation~\citep{wu2025fastdllm,ma2025dkvcache,liu2026dllmcache}.

For rollback-capable decoding, Archer bounds the approximation from prompt reuse and recomputes the response at every step~\citep{he2026archer}. Rider also reuses individual response rows whose recent predictions agree. On a step with the same active prompt rows as a prompt-only cache, each reused response row removes another $N$ query--key pairs per layer, where $N$ is the total sequence length. All active queries still attend to the full sequence. Rider recomputes positions after local input changes or rollback and schedules recomputation to account for context changes elsewhere.

Let $a_t=|\mathcal A_t|$ be the number of active positions at step $t$. Full recomputation processes $N$ query rows against $N$ keys per layer. Rider processes $a_t$ query rows against the same $N$ keys, reducing the attention pair count from $N^2$ to $a_tN$. Projections, feed-forward networks, and the output head also operate on the active rows. On a fixed trajectory of $H$ decoding steps, the ratio of Rider's attention pair count to full recomputation is $\sum_{t=1}^{H}a_t/(HN)$. The same ratio applies to the number of rows processed by the positionwise operations. It includes the initial full recomputation and subsequent scheduled recomputations. Figure~\ref{fig:exp-fixed-trajectory}a measures the latency effect on matched trajectories, including cache bookkeeping.

Consider a window of $h$ steps starting immediately after a stability reset. If a position keeps the same non-MASK input and top-1 prediction with no further invalidation, its recomputation count $n(h)$ is
\begin{equation}
n(h)=\min(h,S)+\left\lfloor\frac{\max(h-S,0)}{T}\right\rfloor
\label{eq:theory-refresh-work}
\end{equation}
The first $S$ recomputations establish stability. Scheduled recomputation then occurs once every $T$ steps as long as the agreement persists. Under the default $S=3$ and $T=8$, long stable runs thus approach one eighth of the position recomputations under full recomputation. The routing rule uses top-1 IDs from the same forward passes that produce decoding outputs, so it needs no separate forward pass to select rows.

Prompt reuse also saves more query-side work as the prompt grows. For example, on a step that reuses all prompt rows and recomputes all response positions, the ideal full-to-cached attention work ratio is $(P+L)/L$. In the matched-input prompt reuse probe, increasing $P$ from $512$ to $2{,}048$ with $L=256$ raises the measured full-to-cached forward speedup from $2.33\times$ to $6.55\times$ (Table~\ref{tab:prompt-forward-scaling}). Rider can further skip response rows when their predictions have stabilized. Actual latency also depends on cache traffic and kernel utilization, as reflected in the fixed-trajectory timings.

\subsection{Decision Robustness under Cache Reuse}
\label{app:theory-robustness}

Archer relates prompt-cache error to a general decoder margin~\citep{he2026archer}. We give explicit margins for the token, acceptance, and rollback decisions in Rider. Consider one step on a shared input $x^{(t)}$. Let $z_i$ and $\tilde z_i$ be the reference and approximate logits at position $i$. The reference uses full recomputation. For a reused position, $\tilde z_i$ denotes the logits that produced the cached prediction and confidence. Let $\epsilon_i$ bound the largest absolute difference between corresponding logits, so $\|\tilde z_i-z_i\|_\infty\le\epsilon_i$. If the largest reference logit exceeds the second largest by more than $2\epsilon_i$, the greedy prediction is unchanged, since the difference between any two logits changes by at most $2\epsilon_i$. Let $c_{i,\mathrm{ref}}^{(t)}$ and $c_i^{(t)}$ be the respective reference and Rider confidences at this step. Then
\begin{equation}
|c_i^{(t)}-c_{i,\mathrm{ref}}^{(t)}|\le \epsilon_i/2.
\label{eq:theory-confidence-error}
\end{equation}
For the softmax probability $p_v$ of vocabulary token $v$, the gradient with respect to the logits has $\ell_1$ norm $2p_v(1-p_v)\le 1/2$. Integrating along the segment from $z_i$ to $\tilde z_i$ bounds the change in every coordinate by $\epsilon_i/2$. Taking the maximum preserves this bound.

With the same acceptance history, decisions relative to Saber's acceptance threshold are preserved if each compared confidence lies more than $\epsilon_i/2$ from that threshold. If too few candidates pass the acceptance threshold, Saber's acceptance floor uses the most confident masked positions to meet a minimum count, up to the number available~\citep{dong2026sabercode}. In that case, the acceptance set is preserved when every selected $i$ exceeds every excluded $j$ in reference confidence by more than $(\epsilon_i+\epsilon_j)/2$. Together with the logit margin at accepted positions, these conditions preserve the set of (position, token ID) writes. The two margins explain how a write set can change even when the token predictions agree, as observed in Table~\ref{tab:additional-write-agreement}.

For rollback, define the reference confidence decline $d_i=c_{i,\mathrm{ref}}^{(t-1)}-c_{i,\mathrm{ref}}^{(t)}$ on the same input history. Rider uses $\tilde d_i=-\Delta_i^{(t)}$ from Equation~\eqref{eq:confidence-decline}, including copied scores at reused positions. If the two confidence errors are bounded by $e_i^{(t-1)}$ and $e_i^{(t)}$, the decline error satisfies $|\tilde d_i-d_i|\le \eta_i$ with $\eta_i=e_i^{(t-1)}+e_i^{(t)}$. In a one-step comparison with a shared previous score, only $e_i^{(t)}$ contributes.

\begin{proposition}[Robustness of the rollback filter]
\label{prop:theory-rollback-margin}
At a nonterminal step, any position with $d_i\le\tau_t-\eta_i$ is retained regardless of its candidate rank. Every $i\in\mathcal C_t$ with $d_i>\tau_t+\eta_i$ is rolled back. In particular, if $\tau_t\ge\eta_i$, a position with nondecreasing reference confidence is protected against rollback caused by estimation error.
\end{proposition}

\begin{proof}
In the first case, $\tilde d_i\le d_i+\eta_i\le\tau_t$, so the position cannot pass the filter even if it enters $\mathcal C_t$. In the second, $\tilde d_i\ge d_i-\eta_i>\tau_t$. Equation~\eqref{eq:rollback-filter} rolls back a candidate exactly when $\tilde d_i>\tau_t$.
\end{proof}

At a fixed decoder state, the rollback sets are nested as $\tau_t$ increases. The positive late threshold therefore allows a larger error budget for retaining candidates with flat or slightly declining confidence. A skipped position has $\tilde d_i=0$ and is protected during reuse. Equation~\eqref{eq:active-positions} limits consecutive skips to $T-1$ steps and triggers earlier recomputation after a local input change or rollback. Recomputation can expose a decline and restore eligibility for rollback.

For a copied score, the confidence error is bounded by the error at the last recomputation at step $r_i$ plus $\sum_{u=r_i+1}^t |c_{i,\mathrm{ref}}^{(u)}-c_{i,\mathrm{ref}}^{(u-1)}|$. This follows from the triangle inequality and has at most $T-1$ drift terms. The interval therefore limits how long confidence drift can accumulate between recomputations. The recomputation error can still reflect cached context elsewhere.

\subsection{Rollback Work and End-to-End Speed}
\label{app:theory-cost}

Consider a suffix that starts with $m_0$ masked response positions and ends with a fully unmasked response. Index the $H$ decoding steps of this continuation by $t$, and let $m_t$ be the mask count at the end of step $t$. Let $w_t$ count MASK-to-token writes and $b_t$ count token-to-MASK rollbacks. A write followed by rollback in the same step contributes one to each count. The mask count obeys $m_t=m_{t-1}-w_t+b_t$, so
\begin{equation}
\sum_{t=1}^{H}w_t=m_0+\sum_{t=1}^{H}b_t,
\qquad
H=\frac{m_0+\sum_{t=1}^{H}b_t}{\bar w},
\quad
\bar w=\frac{1}{H}\sum_{t=1}^{H}w_t .
\label{eq:theory-write-conservation}
\end{equation}
For two completed suffixes from the same checkpoint, each rollback avoided corresponds to exactly one fewer write. The late-threshold comparison in Table~\ref{tab:additional-late-outputs} reduces rollbacks from $108.58$ to $18.60$ per task, equivalent to $89.98$ fewer writes per task under the same completion condition. Equation~\eqref{eq:theory-write-conservation} also identifies the other determinant of step count, the realized number of writes per step.

The time of a trajectory is its step count times its mean step latency. In the MBPP ablation (Table~\ref{tab:exp-ablation}), Saber takes $1.57\times$ as many steps as Rider and its mean step latency is $1.64\times$ as high, for a $2.57\times$ end-to-end speedup. The latency ratio uses the per-task times and step counts reported in Table~\ref{tab:exp-ablation}.

\ifdim\dimexpr\pagegoal-\pagetotal\relax<140pt\newpage\fi
\subsection{When Selective Rollback Improves Quality}
\label{app:theory-quality}

A rollback changes the bidirectional context seen by future steps. Its quality effect can therefore be evaluated by comparing two continuations from the same state. Take a reference policy $\pi_0$ with the same cache, acceptance, and candidate selection rules, which rolls back the entire candidate set. Let $s$ be the state after acceptance and before rollback, including the tokens, cache, decoding history, and remaining step budget. Write $A_0(s)$ for the reference rollback set and $A(s)\subseteq A_0(s)$ for the filtered set. For any first rollback set $B$, define $Q_0(s,B)$ as the expected terminal pass indicator after applying $B$ and continuing with $\pi_0$. The advantage of filtering at $s$ is
\begin{equation}
\begin{aligned}
D(s)&=Q_0(s,A(s))-Q_0(s,A_0(s))\\
&=\Pr(Y_A=1,Y_0=0\mid s)-\Pr(Y_A=0,Y_0=1\mid s),
\end{aligned}
\label{eq:theory-quality-advantage}
\end{equation}
where $Y_A$ and $Y_0$ are the pass indicators of the paired continuations. The second line follows by subtracting the indicators on each pair. Filtering has positive value when it rescues more failures than it turns into failures.

For a full run, we use the finite-horizon form of the performance difference identity~\citep{kakade2002approximately}. Let $V_0(s)=Q_0(s,A_0(s))$, and set $V_0$ at terminal states to their pass indicator. Let $Y_{\mathrm{Rider}}$ and $Y_{\pi_0}$ denote the terminal pass indicators under Rider and $\pi_0$, respectively. Under a finite step budget and a shared initial-state distribution, the expected score gain is
\begin{equation}
\mathbb E[Y_{\mathrm{Rider}}]-\mathbb E[Y_{\pi_0}]
=\mathbb E_{\mathrm{Rider}}\left[\sum_t D(s_t)\right],
\label{eq:theory-run-quality}
\end{equation}
where $s_t$ is the state at the $t$th rollback decision and the sum runs over Rider's nonterminal rollback decisions. Indeed, under Rider, the conditional expected increment $V_0(s_{t+1})-V_0(s_t)$ is $D(s_t)$, because both policies share the transition given the chosen rollback set. Summing telescopes from the reference value at the initial state to Rider's terminal score. Thus beneficial filtering can offset occasional missed corrections, with the net gain determined by the states Rider visits.

The stage schedule retains candidates with observed declines early and asks for stronger evidence later. In the MBPP stage ablation, allowing early rollback improves Pass@1 under either late-stage setting (Figure~\ref{fig:exp-stage-filter}a). Mild early filtering also yields a better state for subsequent decoding. When both prefixes hand off to the same full-recomputation Saber decoder at the stage boundary, the filtered prefix raises the number of passing tasks from $178$ to $185$ and reduces the common decoder's mean continuation from $86.49$ to $79.40$ steps (Table~\ref{tab:additional-stage-outcomes}). At comparable step counts, the threshold rule also attains $44.03\%$ Pass@1 versus $43.09\%$ for sampling from active candidates with confidence drops (Table~\ref{tab:matched-rollback-budget}). These comparisons support a quality benefit from choosing which revisions to make, alongside the direct savings from making fewer of them.

\clearpage

\FloatBarrier
\section{Case Study}
\label{app:case-study}

\begin{figure}[!htbp]
  \centering
  \includegraphics[width=0.97\linewidth]{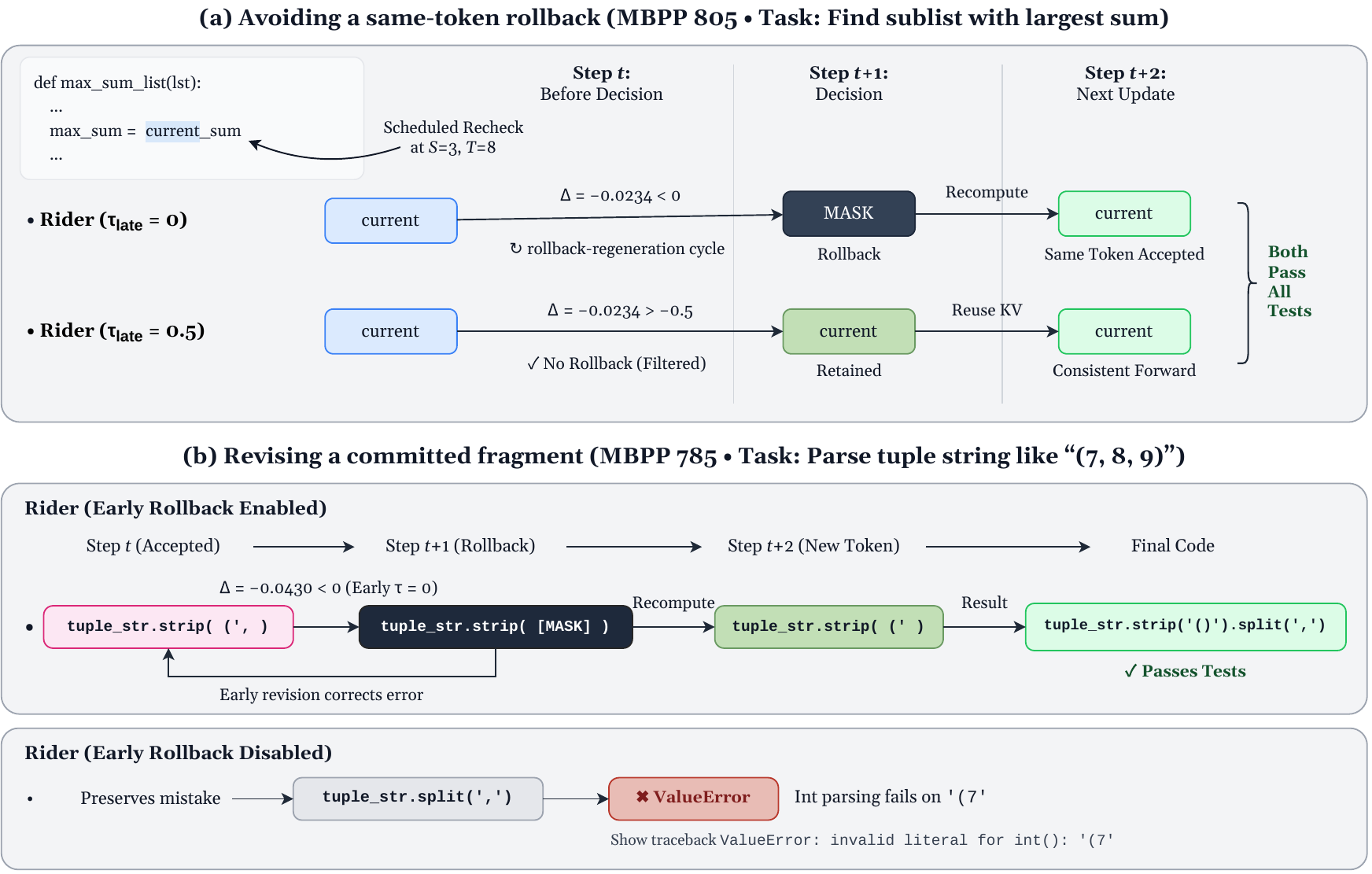}
  \caption{\textbf{Late rollback filtering and early code revision on MBPP.} (a) A shared scheduled recomputation yields different rollback decisions. $\Delta$ abbreviates the confidence change $\Delta_i^{(t)}$. (b) An early rollback in Rider replaces a committed token. The excerpts show the final programs' string-splitting expressions.}
  \label{fig:rider-case-study}
\end{figure}

We inspect two saved MBPP decoding traces with LLaDA-8B-Instruct and Rider's default cache settings ($S=3$, $T=8$). The first case shows how late filtering avoids rolling back a token that would be accepted again. The second follows an early revision that changes how the program parses its input (Figure~\ref{fig:rider-case-study}).

In MBPP~805, both runs reach the same late-stage state and recompute the position of \texttt{current} in \texttt{max\_sum = current\_sum}. Its top-1 prediction stays the same, with $\Delta_i^{(t)}=-0.0234$. The runs first diverge at the rollback decision. With $\tau_{\mathrm{late}}=0$, the decoder remasks the token and accepts the same ID on the next step. Rider's late threshold of $0.5$ filters this candidate, so the next step reuses the recomputed KV states for that position. Both runs produce identical evaluated programs and pass the task tests. This example shows how late-stage filtering avoids redundant rollbacks.

In MBPP~785, Rider's early threshold of zero permits a rollback after a confidence drop. The next acceptance replaces the committed fragment \verb|(',| with \verb|('|, and the resulting expression strips parentheses before splitting the string. With early rollback disabled, the evaluated program splits the string directly. On the test input \texttt{"(7, 8, 9)"}, integer conversion then fails on \texttt{"(7"}. The example shows that early filtering leaves room for revisions that change the code itself.

\clearpage

\FloatBarrier
\section{Ablation Study}
\label{app:ablation-protocol}

We ablate KV reuse and rollback filtering to separate their effects on decoding cost (Table~\ref{tab:exp-ablation}). The reuse-only variant keeps Saber's original rollback rule (Appendix~\ref{app:mechanism-protocols}). It lowers per-step latency by recomputing fewer positions, although decoding takes slightly more steps than Saber. Rollback filtering alone shortens decoding, with per-step latency close to Saber's. With both components, the step reduction outweighs a modest increase in per-step latency relative to reuse alone. Rider consequently reduces total response recomputation and matches Saber's aggregate Pass@1. Reusing after a single recomputation ($S=1$) or omitting scheduled recomputation saves additional time but lowers Pass@1, showing how both controls help balance reuse and quality.

\begin{table}[!htbp]
  \centering
  \caption{MBPP ablations. Spd. uses native LLaDA. Recomp.\ counts recomputed response positions. \emph{Only} isolates one component. \emph{No scheduled recomp.} retains recomputation after input changes or rollback.}
  \label{tab:exp-ablation}
  \footnotesize
  \setlength{\tabcolsep}{3.5pt}
  \begin{tabular}{@{}ccccccc@{}}
    \toprule
    Decoder & Pass@1 (\%) & s/task & Steps/task & Spd. & Recomp./step & Recomp./task \\
    \midrule
    LLaDA & 43.56 & 14.30 & 256 & $1.00\times$ & 256.00 & 65,536 \\
    Saber & \textbf{44.03} & 8.19 & 148.87 & $1.75\times$ & 256.00 & 38{,}111 \\
    Rider (filtering only) & 42.62 & 5.80 & 104.99 & $2.46\times$ & 256.00 & 26{,}878 \\
    Rider (KV reuse only) & 42.15 & 4.86 & 152.33 & $2.94\times$ & 145.27 & 22{,}129 \\
    Rider ($S=1$) & 37.70 & 2.75 & 87.31 & $5.20\times$ & 145.12 & 12{,}671 \\
    Rider (no scheduled recomp.) & 39.34 & 2.78 & 92.57 & $5.14\times$ & 140.54 & 13{,}010 \\
    Rider & \textbf{44.03} & 3.19 & 94.81 & $4.48\times$ & 154.89 & 14{,}685 \\
    \bottomrule
  \end{tabular}
\end{table}

\clearpage

\FloatBarrier
\section{Results Across Model Backbones}
\label{app:backbone-results}

We extend our evaluation on LLaDA-8B-Instruct \citep{nie2025llada} and examine whether Rider transfers to Dream-v0-Instruct-7B \citep{ye2025dream} and DiffuCoder-7B-cpGRPO \citep{gong2025diffucoder}. All three models are evaluated across the same eight benchmarks. In addition to LiveCodeBench, MBPP, GPQA, and DS-1000 from the main evaluation, we include ClassEval \citep{du2023classeval}, CoderEval \citep{yu2023codereval}, IFEval \citep{zhou2023ifeval}, and PIQA \citep{bisk2019piqa}. For each model, we compare Rider with native decoding and Saber.

\subsection{LLaDA-8B-Instruct}
\label{app:llada-results}

On LLaDA, Rider reduces generation time and decoding steps across all eight benchmarks relative to both native decoding and Saber (Table~\ref{tab:llada-all}). With the default $\tau_{\mathrm{late}}=0.5$, Rider matches Saber's Pass@1 on MBPP and improves scores on GPQA, IFEval, and PIQA. It also achieves higher scores on LiveCodeBench, DS-1000, ClassEval, and CoderEval, with late thresholds of 0.7, 0.1, 0.6, and 0.01, respectively.

\begin{table}[!htbp]
  \centering
  \caption{LLaDA-8B-Instruct results. Score reports Pass@1 or accuracy (\%). Spd. is Rider's speedup over native LLaDA decoding.}
  \label{tab:llada-all}
  \small
  \setlength{\tabcolsep}{2.1pt}
  \begin{tabular*}{\linewidth}{@{\extracolsep{\fill}}ccc*{3}{ccc}c@{}}
    \toprule
     & & & \multicolumn{3}{c}{LLaDA} & \multicolumn{3}{c}{Saber}
     & \multicolumn{4}{c}{Rider} \\
    \cmidrule(lr){4-6}\cmidrule(lr){7-9}\cmidrule(l){10-13}
    Benchmark & Units & Len.
     & Score & s/task & Steps
     & Score & s/task & Steps
     & Score & s/task & Steps & Spd. \\
    \midrule
    LiveCodeBench & 400 & 256 & 8.75 & 28.32 & 256 & 8.50 & 18.77 & 163.70 & 10.25 & 4.79 & 108.17 & $5.91\times$ \\
    GPQA & 448 & 256 & 30.58 & 16.86 & 256 & 31.92 & 11.40 & 174.34 & 34.82 & 4.84 & 136.15 & $3.49\times$ \\
    DS-1000 & 1000 & 256 & 8.10 & 20.27 & 256 & 8.80 & 11.66 & 156.55 & 8.90 & 3.80 & 110.46 & $5.33\times$ \\
    ClassEval & 410 & 1024 & 22.44 & 167.05 & 1024 & 22.68 & 99.08 & 611.05 & 23.41 & 32.24 & 369.52 & $5.18\times$ \\
    IFEval & 541 & 256 & 44.73 & 11.88 & 256 & 44.36 & 9.41 & 201.75 & 45.10 & 4.27 & 136.20 & $2.78\times$ \\
    MBPP & 427 & 256 & 43.56 & 14.30 & 256 & 44.03 & 8.19 & 148.87 & 44.03 & 3.19 & 94.81 & $4.48\times$ \\
    PIQA & 1838 & 256 & 83.03 & 12.74 & 256 & 82.70 & 12.09 & 242.61 & 83.03 & 4.92 & 150.42 & $2.59\times$ \\
    CoderEval & 230 & 512 & 16.96 & 46.81 & 512 & 16.09 & 35.46 & 397.54 & 16.52 & 11.01 & 230.93 & $4.25\times$ \\
    \bottomrule
  \end{tabular*}
\end{table}

\FloatBarrier
\subsection{Dream-v0-Instruct-7B}
\label{app:dream-results}

On Dream, Rider's gains over Saber span code generation, scientific reasoning, and instruction following, with higher scores on five of the eight benchmarks (Table~\ref{tab:dream-results}). Rider improves performance on LiveCodeBench and ClassEval at the default $\tau_{\mathrm{late}}=0.5$, which is also used for CoderEval. For the remaining benchmarks, we set $\tau_{\mathrm{late}}$ to 0.8 for GPQA and MBPP, 0.3 for DS-1000, 0.9 for IFEval, and 0.75 for PIQA. Across the suite, Rider takes fewer decoding steps and less time per task than both native Dream decoding and Saber.

\begin{table}[!htbp]
  \centering
  \caption{Dream-v0-Instruct-7B results. Score reports Pass@1 or accuracy (\%). Spd. is Rider's speedup over native Dream decoding.}
  \label{tab:dream-results}
  \small
  \setlength{\tabcolsep}{2.1pt}
  \begin{tabular*}{\linewidth}{@{\extracolsep{\fill}}ccc*{3}{ccc}c@{}}
    \toprule
     & & & \multicolumn{3}{c}{Dream} & \multicolumn{3}{c}{Saber}
     & \multicolumn{4}{c}{Rider} \\
    \cmidrule(lr){4-6}\cmidrule(lr){7-9}\cmidrule(l){10-13}
    Benchmark & Units & Len.
     & Score & s/task & Steps
     & Score & s/task & Steps
     & Score & s/task & Steps & Spd. \\
    \midrule
    LiveCodeBench & 400 & 256 & 6.75 & 23.15 & 256 & 8.00 & 15.11 & 168.00 & 10.50 & 3.22 & 85.00 & $7.19\times$ \\
    GPQA & 448 & 256 & 32.37 & 15.17 & 256 & 31.92 & 9.78 & 168.56 & 34.82 & 2.02 & 68.32 & $7.50\times$ \\
    DS-1000 & 1000 & 256 & 18.50 & 17.43 & 256 & 17.60 & 14.18 & 217.28 & 18.60 & 3.60 & 109.12 & $4.85\times$ \\
    ClassEval & 410 & 1024 & 3.17 & 143.01 & 1024 & 2.20 & 136.09 & 985.54 & 6.83 & 41.83 & 560.72 & $3.42\times$ \\
    IFEval & 541 & 256 & 22.18 & 11.10 & 256 & 19.41 & 7.70 & 178.24 & 33.64 & 2.36 & 87.70 & $4.70\times$ \\
    MBPP & 427 & 256 & 46.14 & 13.03 & 256 & 52.69 & 9.73 & 192.84 & 51.99 & 2.57 & 84.77 & $5.08\times$ \\
    PIQA & 1838 & 256 & 89.06 & 11.93 & 256 & 89.12 & 11.51 & 247.62 & 88.36 & 3.86 & 127.58 & $3.09\times$ \\
    CoderEval & 230 & 512 & 5.65 & 39.16 & 512 & 6.09 & 31.59 & 430.17 & 5.65 & 14.36 & 354.89 & $2.73\times$ \\
    \bottomrule
  \end{tabular*}
\end{table}

\FloatBarrier
\subsection{DiffuCoder-7B-cpGRPO}
\label{app:diffucoder-results}

On DiffuCoder, Saber uses nearly as many steps as native decoding. Rider reduces both the step count and the time per step, yielding a $2.75$--$4.64\times$ speedup over Saber (Table~\ref{tab:diffucoder-results}). The largest gain comes on LiveCodeBench, where Rider matches Saber's Pass@1 with $\tau_{\mathrm{late}}=0.8$. Scores improve on ClassEval, IFEval, and PIQA with late thresholds of $0.85$, $0.95$, and $0.05$, respectively. Rider also substantially reduces generation time on GPQA, DS-1000, and MBPP with $\tau_{\mathrm{late}}=0$, and on CoderEval with $\tau_{\mathrm{late}}=0.2$.

\begin{table}[!htbp]
  \centering
  \caption{DiffuCoder-7B-cpGRPO results. Score reports Pass@1 or accuracy (\%). Spd. is Rider's speedup over native DiffuCoder decoding.}
  \label{tab:diffucoder-results}
  \small
  \setlength{\tabcolsep}{2.1pt}
  \begin{tabular*}{\linewidth}{@{\extracolsep{\fill}}ccc*{3}{ccc}c@{}}
    \toprule
     & & & \multicolumn{3}{c}{DiffuCoder} & \multicolumn{3}{c}{Saber}
     & \multicolumn{4}{c}{Rider} \\
    \cmidrule(lr){4-6}\cmidrule(lr){7-9}\cmidrule(l){10-13}
    Benchmark & Units & Len.
     & Score & s/task & Steps
     & Score & s/task & Steps
     & Score & s/task & Steps & Spd. \\
    \midrule
    LiveCodeBench & 400 & 256 & 14.25 & 22.77 & 256 & 15.50 & 21.00 & 236.38 & 15.50 & 4.52 & 119.81 & $5.04\times$ \\
    GPQA & 448 & 256 & 28.13 & 15.25 & 256 & 28.57 & 14.91 & 250.75 & 26.79 & 4.04 & 124.29 & $3.77\times$ \\
    DS-1000 & 1000 & 256 & 22.70 & 17.58 & 256 & 22.80 & 17.10 & 249.46 & 21.90 & 4.51 & 132.55 & $3.90\times$ \\
    ClassEval & 410 & 1024 & 37.32 & 141.29 & 1024 & 39.02 & 138.06 & 1018.08 & 43.66 & 50.14 & 659.29 & $2.82\times$ \\
    IFEval & 541 & 256 & 33.09 & 11.35 & 256 & 34.75 & 10.29 & 232.81 & 35.12 & 3.25 & 108.21 & $3.49\times$ \\
    MBPP & 427 & 256 & 60.42 & 12.78 & 256 & 60.66 & 12.37 & 248.74 & 60.42 & 4.31 & 139.06 & $2.96\times$ \\
    PIQA & 1838 & 256 & 77.97 & 11.56 & 256 & 76.22 & 11.46 & 254.87 & 79.05 & 3.81 & 128.17 & $3.03\times$ \\
    CoderEval & 230 & 512 & 11.30 & 39.62 & 512 & 10.87 & 39.06 & 510.03 & 10.43 & 11.11 & 256.01 & $3.57\times$ \\
    \bottomrule
  \end{tabular*}
\end{table}

\clearpage

\FloatBarrier
\section{Transfer to Another Rollback-Capable Decoder}
\label{app:wino-transfer}

We test Rider on WINO~\citep{hong2025wino}, which verifies committed tokens through an auxiliary \emph{shadow block} of masked positions sharing position IDs with the current response block. On LiveCodeBench, we compare the original WINO decoder with two variants that apply either Rider's KV reuse alone or the full Rider method. Both retain shadow verification. Appendix~\ref{app:wino-protocol} specifies the decoding and evaluation protocol.

\begin{table}[!htbp]
  \centering
  \caption{LiveCodeBench results with WINO. Spd. is relative to WINO.}
  \label{tab:wino-transfer}
  \small
  \setlength{\tabcolsep}{4pt}
  \begin{tabular}{@{}ccccc@{}}
    \toprule
    Decoder & Pass@1 (\%) & s/task & Steps/task & Spd. \\
    \midrule
    WINO & 11.50 & 14.545 & 99.49 & $1.00\times$ \\
    WINO + KV reuse & 11.50 & 6.653 & 104.34 & $2.19\times$ \\
    WINO + Rider & 11.75 & 6.350 & 98.59 & $2.29\times$ \\
    \bottomrule
  \end{tabular}
\end{table}

The reuse-only variant recomputes about 72\% fewer main-sequence positions per forward pass, lowering per-step latency enough to speed up decoding despite taking slightly more steps than WINO (Table~\ref{tab:wino-transfer}). The full Rider variant adds rollback filtering to KV reuse, reducing rollback activity and shortening decoding with little change in per-step latency. This variant also achieves a slightly higher Pass@1 than both WINO and the reuse-only variant.

\clearpage

\section{Composition of Rollback Candidates}
\label{app:rollback-candidates}

Using the event definitions in Appendix~\ref{app:selection-protocols}, we classify the rollbacks recorded under Saber's original rule to identify which ones Rider's threshold would suppress. The two reference decoders use full recomputation (Saber) or Rider's KV reuse with rollback filtering disabled. We apply the threshold schedule to the recorded events using $\tau_{\mathrm{early}}=0$ and $\tau_{\mathrm{late}}=0.5$.

Table~\ref{tab:rollback-candidates} shows that nearly a quarter (23.11\%) of recorded rollbacks with unfiltered KV reuse target positions whose confidence stays flat or rises. Saber also selects such positions under full recomputation, where a positive drop requirement would filter those candidates. In the late stage, a stricter threshold would primarily screen out small confidence drops at active positions, focusing revisions on larger declines.

\begin{table}[!htbp]
  \centering
  \caption{Composition of recorded MBPP rollback events. Unfiltered KV reuse combines Rider's cache policy with Saber's original rollback rule. Reused positions keep their cached confidence. Active positions recompute confidence. $\Delta$ and $\tau$ abbreviate the step's confidence change $\Delta_i^{(t)}$ and rollback threshold $\tau_t$ (Equations~\eqref{eq:confidence-decline} and~\eqref{eq:rollback-schedule}).}
  \label{tab:rollback-candidates}
  \footnotesize
  \setlength{\tabcolsep}{2.8pt}
  \begin{tabular}{@{}cccccc@{}}
    \toprule
    Reference and stage & Events & Reused $\Delta=0$ & Active $\Delta\geq0$ & Active $-\tau\leq\Delta<0$ & Active $\Delta<-\tau$ \\
    \midrule
    Saber, all steps & 119,713 & 0.00\% & 14.74\% & 25.50\% & 59.76\% \\
    Unfiltered KV reuse, all steps & 120,096 & 10.34\% & 12.77\% & 28.28\% & 48.61\% \\
    Unfiltered KV reuse, late steps & 58,054 & 3.23\% & 4.28\% & 58.51\% & 33.98\% \\
    \bottomrule
  \end{tabular}
\end{table}

\clearpage

\FloatBarrier
\section{Threshold vs. Random Rollback Selection}
\label{app:matched-rollback-budget}

To test whether larger confidence drops help identify which positions to roll back, we compare Rider with randomized selection on MBPP. At each decoding step, every variant applies the same threshold to its current candidates to determine the number of positions to roll back. Rider rolls back the candidates that satisfy the threshold. The controls use the sampling protocol in Appendix~\ref{app:selection-protocols} to draw the same number of positions from all candidates, from active candidates, or from active candidates with a confidence drop. The last control agrees with Rider during the early stage, so this comparison tests the value of using the magnitude of the decline in the late stage. All variants take a similar number of decoding steps (Table~\ref{tab:matched-rollback-budget}). The closest random control nearly matches Rider's decoding cost, suggesting that the threshold-derived budget accounts for most of the step savings. At comparable cost, threshold-based selection achieves slightly higher Pass@1.

\begin{table}[!htbp]
  \centering
  \caption{Rollback selection on 427 MBPP tasks. The random controls use Rider's per-step budget rule and sample from all candidates, active candidates, or active candidates with $\Delta<0$. Here $\Delta$ abbreviates $\Delta_i^{(t)}$ from Equation~\eqref{eq:confidence-decline}.}
  \label{tab:matched-rollback-budget}
  \footnotesize
  \setlength{\tabcolsep}{4pt}
  \begin{tabular}{@{}ccccc@{}}
    \toprule
    Selection rule & Pass@1 (\%) & s/task & Steps/task & Recomp./task \\
    \midrule
    Threshold (Rider) & 44.03 & 3.191 & 94.81 & 14,684.72 \\
    Random among all candidates & 42.39 & 3.174 & 92.94 & 14,387.55 \\
    Random among active candidates & 42.15 & 3.213 & 94.02 & 14,587.02 \\
    Random among active candidates with $\Delta<0$ & 43.09 & 3.240 & 94.77 & 14,675.05 \\
    \bottomrule
  \end{tabular}
\end{table}

\clearpage

\FloatBarrier
\section{Late Rollback Threshold Sensitivity}
\label{app:threshold-sweep}

We vary $\tau_{\mathrm{late}}$ on LiveCodeBench with LLaDA-8B-Instruct, keeping the other decoding settings fixed as specified in Appendix~\ref{app:decoding-metrics}. Raising the threshold reduces the number of decoding steps, but the savings taper off at higher thresholds, where Pass@1 also declines (Table~\ref{tab:threshold-sweep}). We use $\tau_{\mathrm{late}}=0.7$ in the main comparison because it requires the fewest steps among the settings that achieve the highest Pass@1.

\begin{table}[!htbp]
  \centering
  \caption{Sensitivity to $\tau_{\mathrm{late}}$ on LiveCodeBench with LLaDA-8B-Instruct.}
  \label{tab:threshold-sweep}
  \footnotesize
  \setlength{\tabcolsep}{3.2pt}
  \begin{tabular*}{.49\linewidth}[t]{@{\extracolsep{\fill}}cccc@{}}
    \toprule
    $\tau_{\mathrm{late}}$ & Pass@1 (\%) & s/task & Steps/task \\
    \midrule
    Saber & 8.50 & 18.772 & 163.70 \\
    0 & 9.25 & 6.185 & 147.16 \\
    0.01 & 8.75 & 6.042 & 143.17 \\
    0.02 & 9.25 & 5.995 & 141.73 \\
    0.03 & 9.75 & 5.946 & 140.36 \\
    0.04 & 9.75 & 5.912 & 139.49 \\
    0.05 & 10.00 & 5.893 & 138.84 \\
    0.10 & 10.00 & 5.758 & 134.96 \\
    0.15 & 9.00 & 5.646 & 131.55 \\
    \bottomrule
  \end{tabular*}\hfill
  \begin{tabular*}{.49\linewidth}[t]{@{\extracolsep{\fill}}cccc@{}}
    \toprule
    $\tau_{\mathrm{late}}$ & Pass@1 (\%) & s/task & Steps/task \\
    \midrule
    0.20 & 10.00 & 5.500 & 127.76 \\
    0.30 & 9.50 & 5.262 & 121.29 \\
    0.40 & \textbf{10.25} & 5.082 & 116.35 \\
    0.50 & \textbf{10.25} & 4.925 & 111.91 \\
    0.60 & 10.00 & 4.830 & 109.20 \\
    \textbf{0.70} & \textbf{10.25} & 4.793 & 108.17 \\
    0.80 & 9.50 & 4.775 & 107.65 \\
    0.90 & 9.50 & 4.768 & 107.52 \\
    1.00 & 9.50 & 4.768 & 107.48 \\
    \bottomrule
  \end{tabular*}
  \par\vspace{3pt}
\end{table}

\clearpage

\FloatBarrier
\section{Prompt-Length Scaling}
\label{app:prompt-scaling}

Longer prompts increase the work repeated by full recomputation.
In long-horizon LLM agents, ASTC~\citep{he2026astc} compresses selected context representations into soft tokens to build smaller, reusable KV caches.
Rider's end-to-end advantage over both baselines grows at every measured prompt length (Table~\ref{tab:prompt-scaling}). Rider uses roughly the same number of steps throughout the sweep, while the ratio of Saber's per-step time to Rider's rises from $2.15\times$ to $3.45\times$. In the matched-state probe, the speedup of prompt KV reuse over full recomputation grows from $2.33\times$ to $6.55\times$ (Table~\ref{tab:prompt-forward-scaling}). Both measurements indicate that the widening speedup comes primarily from savings within each step as the prompt grows.

\begin{table}[!htbp]
  \centering
  \caption{End-to-end scaling with prompt length $P$ in tokens. Spd. is relative to native LLaDA at the same length.}
  \label{tab:prompt-scaling}
  \small
  \setlength{\tabcolsep}{2.5pt}
  \begin{tabular*}{\linewidth}{@{\extracolsep{\fill}}c*{5}{cc}@{}}
    \toprule
     & \multicolumn{2}{c}{$P=512$} & \multicolumn{2}{c}{$P=768$}
     & \multicolumn{2}{c}{$P=1024$} & \multicolumn{2}{c}{$P=1536$} & \multicolumn{2}{c}{$P=2048$} \\
    \cmidrule(lr){2-3}\cmidrule(lr){4-5}\cmidrule(lr){6-7}\cmidrule(lr){8-9}\cmidrule(l){10-11}
    Method & s/task & Spd. & s/task & Spd.
           & s/task & Spd. & s/task & Spd.
           & s/task & Spd. \\
    \midrule
    LLaDA & 22.49 & $1.00\times$ & 32.13 & $1.00\times$ & 39.35 & $1.00\times$ & 58.19 & $1.00\times$ & 73.16 & $1.00\times$ \\
    Saber & 14.06 & $1.60\times$ & 21.02 & $1.53\times$ & 26.34 & $1.49\times$ & 38.63 & $1.51\times$ & 49.71 & $1.47\times$ \\
    \textbf{Rider} & \textbf{4.75} & {\boldmath $4.73\times$} & \textbf{5.32} & {\boldmath $6.04\times$}
      & \textbf{6.30} & {\boldmath $6.25\times$} & \textbf{7.93} & {\boldmath $7.34\times$}
      & \textbf{9.48} & {\boldmath $7.72\times$} \\
    \bottomrule
  \end{tabular*}
\end{table}

\begin{table}[!htbp]
  \centering
  \caption{Mean forward latency across prompt lengths. Speedup is relative to full recomputation.}
  \label{tab:prompt-forward-scaling}
  \small
  \setlength{\tabcolsep}{5pt}
  \begin{tabular*}{0.88\linewidth}{@{\extracolsep{\fill}}cccc@{}}
    \toprule
    Prompt length & Full recomputation (ms) & Reuse prompt KV (ms) & Speedup \\
    \midrule
    512  & 84.04  & 36.12 & {\boldmath $2.33\times$} \\
    768  & 119.85 & 36.83 & {\boldmath $3.25\times$} \\
    1024 & 146.94 & 37.92 & {\boldmath $3.88\times$} \\
    1536 & 218.06 & 39.92 & {\boldmath $5.46\times$} \\
    2048 & 274.11 & 41.84 & {\boldmath $6.55\times$} \\
    \bottomrule
  \end{tabular*}
\end{table}

\clearpage

\FloatBarrier
\section{Response-Length Scaling}
\label{app:response-scaling}

Increasing the response budget raises generation time for all three methods. Rider remains faster than Saber on every paired task at each reported length (Table~\ref{tab:response-scaling}). Its per-step advantage over Saber narrows as the response budget grows, but the end-to-end speedup over Saber is largest at 1,024 tokens. At that length, Saber takes $1.68\times$ as many steps as Rider, the largest step-count gap in relative terms. Rider's speedup over native LLaDA is smaller at the longest reported budget, where Rider gains less in both steps and time per step.

\begin{table}[!htbp]
  \centering
  \caption{End-to-end scaling with response budget $L$ in tokens. Spd. uses native LLaDA at each budget.}
  \label{tab:response-scaling}
  \small
  \setlength{\tabcolsep}{5pt}
  \begin{tabular}{@{}c*{3}{cc}@{}}
    \toprule
     & \multicolumn{2}{c}{$L=256$} & \multicolumn{2}{c}{$L=512$} & \multicolumn{2}{c}{$L=1024$} \\
    \cmidrule(lr){2-3}\cmidrule(lr){4-5}\cmidrule(l){6-7}
    Method & s/task & Spd. & s/task & Spd.
           & s/task & Spd. \\
    \midrule
    LLaDA & 22.16 & $1.00\times$ & 63.12 & $1.00\times$ & 183.03 & $1.00\times$ \\
    Saber & 13.89 & $1.60\times$ & 39.69 & $1.59\times$ & 155.68 & $1.18\times$ \\
    \textbf{Rider} & \textbf{4.68} & {\boldmath $4.74\times$} & \textbf{13.42} & {\boldmath $4.70\times$}
      & \textbf{45.93} & {\boldmath $3.99\times$} \\
    \bottomrule
  \end{tabular}
\end{table}

\clearpage

\FloatBarrier
\section{Additional Results on KV Reuse and Rollback Filtering}
\label{app:additional-decoding-results}

We report the underlying comparisons for Figures~\ref{fig:exp-kv-decisions}, \ref{fig:exp-late-rollback}, and~\ref{fig:exp-stage-filter} on MBPP with LLaDA-8B-Instruct. Appendix~\ref{app:mechanism-protocols} describes how we select checkpoints and construct the decoding runs.

For Figure~\ref{fig:exp-kv-decisions}a, we also compare Rider with a full-recomputation control that also processes all query positions. The exact write-match count changes little relative to the matched-query control. At most checkpoints with a write mismatch, the sets of written positions differ. At positions written by only one run, both runs usually predict the same top token (Table~\ref{tab:additional-write-agreement}). This is consistent with Saber's acceptance decisions depending on confidence as well as token identity.

\begin{table}[!htbp]
  \centering
  \caption{Agreement on writes in the step following the shared checkpoint. The last two rows use the matched-query control.}
  \label{tab:additional-write-agreement}
  \footnotesize
  \setlength{\tabcolsep}{6pt}
  \begin{tabular}{@{}cc@{}}
    \toprule
    Outcome & Count \\
    \midrule
    Exact write match, matched queries & 338 / 427 \\
    Exact write match, all queries & 335 / 427 \\
    Position set differs among mismatches & 86 / 89 \\
    Top token agrees at singly written positions & 150 / 155 \\
    \bottomrule
  \end{tabular}
\end{table}

Starting from the response states compared in Figure~\ref{fig:exp-kv-decisions}b, both runs continue with full-recomputation Saber. Of the 349 tasks with different response states after the probed rollback, 245 finish with identical token sequences. Of the 78 tasks whose response states agree at that point, nine finish with different sequences. Final disagreement occurs on 77 of 338 tasks with identical writes in the probed step and on 36 of 89 tasks with different writes.

After the shared early trajectory, stricter filtering reduces suffix rollbacks with a small net change in tasks passed. Nearly all final token-ID differences occur at positions that had never been accepted at the switch (Table~\ref{tab:additional-late-outputs}).

\begin{table}[!htbp]
  \centering
  \caption{Rollbacks and final outputs after varying the late threshold at a shared checkpoint. The last row counts differences at positions never accepted at the switch among all positions with different final token IDs.}
  \label{tab:additional-late-outputs}
  \footnotesize
  \setlength{\tabcolsep}{6pt}
  \begin{tabular}{@{}ccc@{}}
    \toprule
    Outcome & $\tau_{\mathrm{late}}=0$ & $\tau_{\mathrm{late}}=0.5$ \\
    \midrule
    Suffix rollbacks/task & 108.58 & 18.60 \\
    Tasks passed & 187 & 188 \\
    Never-accepted / all differing IDs & \multicolumn{2}{c@{}}{24{,}900 / 24{,}964} \\
    \bottomrule
  \end{tabular}
\end{table}

\begin{samepage}
The stage comparisons distinguish the value of early revisions from the effect of filtering them. Enabling rollback in the early stage increases the number of tasks passed under either late-stage setting. For either early-stage setting, enabling late rollback changes which tasks pass while leaving the total unchanged. In the shared-continuation comparison, the early-filtered run reaches the boundary sooner and still needs fewer steps once both runs switch to full-recomputation Saber (Table~\ref{tab:additional-stage-outcomes}).
\par
\end{samepage}

\begin{table}[!htbp]
  \centering
  \caption{Steps and final outcomes when both prefixes continue with the same Saber decoder.}
  \label{tab:additional-stage-outcomes}
  \footnotesize
  \setlength{\tabcolsep}{6pt}
  \begin{tabular}{@{}ccc@{}}
    \toprule
    Outcome & Original rollback & Early filter \\
    \midrule
    Steps to switch/task & 64.70 & 48.13 \\
    Saber steps after switch/task & 86.49 & 79.40 \\
    Tasks passed & 178 & 185 \\
    Exclusive passes & 18 & 25 \\
    \bottomrule
  \end{tabular}
\end{table}

\clearpage

\FloatBarrier
\section{Experimental Details}
\label{app:experiment-settings}

\subsection{Benchmarks and Evaluation}

We evaluate the 427 problems from the sanitized MBPP split with their provided assertions~\citep{austin2021mbpp} and the 400 problems in LiveCodeBench release v1 with its public and private tests~\citep{jain2024livecodebench}. DS-1000 checks execution and API usage constraints~\citep{lai2023ds1000}. In ClassEval, we assemble 410 separately generated methods into 100 classes and map class-level tests back to the methods~\citep{du2023classeval}. CoderEval uses the Python tasks and official project-level tests~\citep{yu2023codereval}. We use the main GPQA split and the PIQA validation split~\citep{rein2023gpqa,bisk2019piqa}. IFEval uses strict prompt-level accuracy, the percentage of prompts whose outputs satisfy every instruction under the strict checks~\citep{zhou2023ifeval}.

\subsection{Decoding and Efficiency Metrics}
\label{app:decoding-metrics}

Unless specified otherwise, Rider uses $S=3$, $T=8$, $\tau_{\mathrm{early}}=0$, and a switch at $\rho=0.5$ (Equation~\eqref{eq:rollback-schedule}). On LLaDA, candidate ranking and filtering use the change in maximum prediction probability. On Dream and DiffuCoder, Saber and Rider use an acceptance floor of two tokens and a rollback divisor of two. The acceptance floor sets the minimum number of positions to accept when enough masked positions remain. The rollback divisor scales the number of newly accepted positions when computing the quota~\citep{dong2026saber,dong2026sabercode}. For these backbones, Rider retains Saber's ranking by probability change for the committed token and applies the filter to $\Delta_i^{(t)}$, the change in maximum prediction probability. LiveCodeBench runs for both models use code-prefill prompts and fenced-body extraction. Tables~\ref{tab:llada-all}, \ref{tab:dream-results}, and~\ref{tab:diffucoder-results} list response lengths.

We report generation time and decoding steps per task. Time excludes scoring and diagnostic replay. Per-step latency divides total generation time by total decoding steps. Speedup is relative to native LLaDA in Tables~\ref{tab:exp-main}, \ref{tab:exp-ablation}, and~\ref{tab:llada-all}, native Dream in Table~\ref{tab:dream-results}, and native DiffuCoder in Table~\ref{tab:diffucoder-results}.

\subsection{WINO Transfer Protocol}
\label{app:wino-protocol}

All variants use LLaDA-8B-Instruct on the same 400 LiveCodeBench v1 tasks. WINO decodes greedily in two 128-token blocks, using thresholds of 0.8 for acceptance and 0.9 for shadow verification. Both Rider variants use $S=3$ and $T=8$ for main-sequence KV reuse and recompute the shadow block at every step.

The full Rider variant applies the rollback filter to WINO's selected candidates. It compares successive shadow probabilities for the same committed token and permits rollback when the drop exceeds the threshold. Candidates without a comparable observation follow WINO's original rule. We follow the rollback schedule in Equation~\eqref{eq:rollback-schedule} with $\tau_{\mathrm{early}}=0$ and $\tau_{\mathrm{late}}=0.3$.

We rotate the execution order across tasks on the same GPU. Generation time includes cache and filtering costs. We score the resulting programs separately with the official LiveCodeBench tests.

\subsection{Rollback Candidate and Selection Protocols}
\label{app:selection-protocols}

The composition analysis counts each recorded response-region non-MASK-to-MASK transition, including special tokens and same-step reversals. Repeated rollbacks of the same position count as separate events. We record whether a position was recomputed and classify each event using the confidence change and threshold in Equations~\eqref{eq:confidence-decline} and~\eqref{eq:rollback-filter}. The confidence history starts at zero, so first-step events with positive confidence fall in the active $\Delta\geq0$ category.

In the matched-budget experiment, we start all four variants from the prompt. Each step obtains the original rollback candidates, then sets $k$ to the number that satisfy Equation~\eqref{eq:rollback-filter} with $\tau_{\mathrm{early}}=0$ and $\tau_{\mathrm{late}}=0.5$. The random variants draw $k$ positions without replacement from all candidates, active candidates, or active candidates with $\Delta<0$. Each uses a seed derived from seed 42 and the task ID. The last pool agrees with Rider's selection in the early stage, so the choice of positions differs only after the switch.

\subsection{Length-Scaling Protocols}
\label{app:length-scaling-protocols}

We vary prompt and response lengths separately. Both sweeps use LLaDA-8B-Instruct on the same 32 LiveCodeBench v1 tasks (seed 42), with fixed auxiliary text added to reach the target prompt lengths. Rider uses $\tau_{\mathrm{late}}=0.5$ and the cache settings in Appendix~\ref{app:decoding-metrics}. End-to-end timing covers the full trajectory, including cache construction and scheduled recomputations.

\paragraph{Prompt length scaling.} We vary $P$ from 512 to 2,048 with $L=256$. For Table~\ref{tab:prompt-forward-scaling}, we time full recomputation and a forward pass with prebuilt prompt KV states on the same fully masked response. We average twelve timed forward passes for each path and length.

\paragraph{Response length scaling.} We fix $P=512$ and test $L\in\{256,512,1024\}$. We measured the shared setting of 512 prompt tokens and a 256-token response budget separately for each sweep. Each table reports its own measurements.

\subsection{Controlled Analysis Protocols}
\label{app:mechanism-protocols}

All controlled analyses use LLaDA-8B-Instruct on the 427 MBPP tasks with 256 response positions. The filtered component variants use $\tau_{\mathrm{late}}=0.5$. Without KV reuse, the decoder recomputes all positions at every step. Without filtering, it uses Saber's original rollback rule. The variant without scheduled recomputation still invalidates states on input changes or rollback. Counts of recomputed positions come from separate replay runs.

\paragraph{Fixed-trajectory timing.} For Figure~\ref{fig:exp-fixed-trajectory}, we replay two full-recomputation Saber trajectories per task, one with the original rollback rule and one with $\tau_{\mathrm{early}}=0$ and $\tau_{\mathrm{late}}=0.5$. All three execution modes use the recorded inputs, rollback events, and stopping step. The two reuse modes share a schedule of prompt positions to recompute, obtained from an untimed Rider replay. The prompt-only mode recomputes all response positions. With response reuse, the executor steps its stability counters from its own top-1 predictions. Inputs and rollback records are preloaded on the GPU. Timing covers executor setup and cleanup, forward passes, top-1 prediction, and response-cache bookkeeping. Speedup intervals use paired task resampling.

\paragraph{One-step replay.} For Figure~\ref{fig:exp-kv-decisions}, we sample one checkpoint per task with seed 42 from the unfiltered reuse runs. The preceding step must roll back an already committed ordinary token, leave another position masked throughout, and permit reuse on the next step. Both executions start from identical tokens and confidence history. The control recomputes full-sequence KV states before reading the same active queries as the reuse run. Each then applies the original Saber rules independently. We compare MASK-to-token writes before rollback and all response token IDs, including MASK, after rollback in that step. To measure final agreement, both branches then use full-recomputation Saber with their respective tokens, commitment flags, and confidence history from the probed step.

\paragraph{Rollback-stage experiments.} For Figure~\ref{fig:exp-late-rollback}, we verify that tokens, histories, and KV states match at the first late-stage forward pass. We use the status of each position at that point and compare final IDs at the same coordinates. In Figure~\ref{fig:exp-stage-filter}a, threshold zero enables rollback of candidates with a confidence decline, while threshold one disables rollback. The switch follows Equation~\eqref{eq:rollback-schedule}. In Figure~\ref{fig:exp-stage-filter}b, each prefix stops at the first completed step with at least half of its response committed. The filtered prefix uses only $\tau_{\mathrm{early}}=0$ before the switch. Full-recomputation Saber resumes from each prefix's tokens, commitment flags, confidence history, and step count.

\FloatBarrier

\end{document}